\pdfoutput=1

\documentclass[english]{article}

\usepackage[T1]{fontenc}
\usepackage[utf8]{inputenc}
\usepackage{lmodern}
\usepackage[english]{babel}
\usepackage{microtype}
\usepackage{threeparttable}
\usepackage{caption}
\usepackage{tcolorbox}
\tcbuselibrary{breakable}
\usepackage{amsmath, amssymb}

\usepackage{algorithm}
\usepackage{algpseudocode}
\usepackage{float}

\usepackage{graphicx}
\usepackage{subcaption}

\usepackage{xcolor}
\definecolor{HermesOrange}{HTML}{F37021}

\usepackage[left=0.55in,right=0.55in,top=0.4in,bottom=0.5in,includeheadfoot]{geometry}

\usepackage{graphicx}
\usepackage{float}
\usepackage{booktabs}
\usepackage{multirow}
\usepackage{siunitx}

\usepackage{amsmath,amssymb}
\usepackage{amsthm}

\theoremstyle{remark}

\theoremstyle{definition}

\theoremstyle{lemma}

\theoremstyle{corollary}

\theoremstyle{proposition}

\usepackage[numbers,sort&compress]{natbib}

\usepackage{animate}

\usepackage[hidelinks]{hyperref}

\makeatother
\title{Latent Activity in Partial Membership Models for Multivariate Counts}
\author{
  Jared N. Lakhani\\
  \texttt{jaredlakhani@gmail.com}
}
\date{} 
\begin{document}
\maketitle
\begin{abstract}
Partial membership models describe observations through
combinations of latent profiles. For multivariate count data,
however, differences in overall activity may be mistaken for
differences in profile membership, even after accounting for
known exposure. We extend the Poisson partial membership
framework by introducing a latent activity multiplier shared
across features within a scaled Dirichlet partial membership
model. The multiplier allows the overall level of expected
counts to vary while preserving their relative pattern.
Three extensions are proposed: three-state, shared Gamma,
and reference-plus-Gamma activity. The latter distinguishes
the prevalence of additional activity variation from its
magnitude, accommodating both concentrated and widespread
variation. For each extension, we derive the joint likelihood
and show how individual activity levels can be interpreted
following Bayesian estimation. Across all ten simulation
scenarios involving distinct profiles and additional count
variation, each extension achieved lower mean absolute
membership error than the ordinary Poisson model.
The reference-plus-Gamma model performed particularly well
when variation was concentrated in a subset of observations.
In one such scenario, it reduced membership error by
approximately 39.5\% and the false mixed-membership rate
from 24.27\% to 2.95\%. An application to 48 professional Call of Duty players
illustrates how the proposed framework provides a richer
characterisation of individual players by allowing their
playing styles and overall activity to be examined separately
across Online and LAN settings.
\end{abstract}

\section{Introduction}
Multivariate count data often describe observations that combine
characteristics of several groups. In sports, for example, a player
may contribute to attacking, defensive, and supporting activities
rather than belong to a single role. Partial membership models
accommodate this through a vector of membership weights, allowing
each observation to combine several latent profiles. For count
data, \citet{Seri2025} develop a Poisson partial membership model
in which profile intensities are combined through a weighted
geometric mean.\\

An important consideration in modelling multivariate counts is
that observations may differ in both the types of events they
record and their overall level of activity. Known exposure, such
as playing time or the number of maps played, accounts for
measured differences in opportunity. However, even after accounting
for exposure, two players with similar playing styles may differ
considerably in their overall activity. For example, one player
may record twice as many shots, passes, and tackles as another,
while maintaining the same relative pattern across these features.
If the available profiles differ in their overall intensities,
the ordinary partial membership model may explain this difference
by assigning the more active player greater membership in a
higher-intensity profile. Consequently, differences in activity
may be mistaken for differences in membership.\\

Allowing Poisson intensities to vary through latent random effects
is an established approach to modelling overdispersion and
dependence in multivariate counts. Examples include the
Poisson-lognormal model of \citet{AitchisonHo1989} and the Poisson
mixture models reviewed by \citet{Inouye2017}. Within a partial
membership framework, however, additional count variation has
implications beyond the variability of the observed counts
themselves. Since the counts are also used to infer profile
memberships, the treatment of this variation can directly affect
how observations are characterised.\\

This paper extends the Poisson partial membership framework of
\citet{Seri2025} by introducing latent activity within a scaled
Dirichlet partial membership model. Each observation is assigned
an unobserved activity multiplier shared across its features.
The multiplier changes all expected feature counts by the same
proportion, preserving their relative pattern. This provides a
separate means of accommodating differences in overall activity,
while retaining the ability to describe observations through
combinations of latent profiles. The framework therefore allows
both an observation's profile composition and its activity
relative to that composition to be estimated.\\

Three extensions are proposed. The three-state model distinguishes
low, reference, and high activity, allowing each observation's
association with these states to be expressed through posterior
probabilities. The shared Gamma model allows activity to vary
continuously across observations. The reference-plus-Gamma model
combines these ideas by retaining an explicit reference group
while allowing continuous departures from reference activity.
An advantage of the latter specification is that it distinguishes
the prevalence of additional activity variation from its magnitude.
Two populations may exhibit the same overall activity variance,
even though one contains a small proportion of observations with
substantial departures from reference activity and the other
contains widespread but smaller departures. The proposed
specification accommodates both possibilities.\\

For each extension, we derive the joint probability mass function
of the observed counts after integrating out the activity
multiplier, together with the corresponding means, variances,
and covariances. We also discuss how posterior activity summaries can be used
to interpret individual activity levels after accounting for
profile membership and exposure.\\

A simulation study examines the contribution of latent activity
to membership estimation, mixed-membership classification, and
predictive performance. Across all ten scenarios involving
distinct profiles and additional count variation, each proposed
extension achieved lower overall membership error than the
ordinary Poisson model. The reference-plus-Gamma model performed
particularly well when activity variation was concentrated in
a subset of observations. Improvements were also observed under
sparse counts, alternative activity distributions, and omitted
feature-specific variation. The experiments further identify
the conditions under which activity and membership are difficult
to distinguish and examine the trade-off between reducing false
mixed-membership classifications and recognising genuine mixtures.\\

An application to 48 professional players from the 2025 Call of
Duty League (CDL) illustrates the practical contribution of the
proposed framework. Player statistics are aggregated separately
for Online and LAN matches, with exposure measured using the
number of maps played in the relevant game mode. In addition
to comparing predictive performance, we examine how the three
extensions describe individual players through both their
estimated profile memberships and latent activity. A detailed
analysis of CDL pro Shotzzy illustrates how differences in a player's
playing style can be investigated separately from differences
in overall activity. The appendices extend this analysis to
all 48 players.\\

The remainder of the paper presents the model specifications,
Bayesian estimation, and predictive assessment. The simulation
study then examines the performance of the proposed extensions,
followed by the Call of Duty application. The final section
discusses the main findings and opportunities for further
development.

\section{Model Specification}

\subsection{Partial Membership}

Suppose that observation $i$ is associated with a latent membership vector
\[
\boldsymbol{\tau}_i
=
(\tau_{i1},\ldots,\tau_{iK})^\top,
\qquad
\tau_{ik}\geq 0,
\qquad
\sum_{k=1}^{K}\tau_{ik}=1.
\]
The entry $\tau_{ik}$ represents the degree of membership in profile $k$.
If one membership weight is close to one, the observation belongs mainly to that profile. If several weights are relatively large, the observation combines characteristics of those profiles.\\

This interpretation differs from uncertainty about a single cluster
assignment in a finite mixture model. For example,
$\boldsymbol{\tau}_i=(0.7,0.3)$ assigns partial membership to both profiles;
it does not simply represent a $70\%$ probability that the observation
belongs entirely to the first profile. The membership weights are not directly observed, so their
estimated values remain subject to uncertainty.\\

The partial membership framework was developed by \citet{Heller2008}.
For count data, \citet{Seri2025} combine profile-specific Poisson
intensities through a weighted geometric mean. We retain this conditional
count formulation and introduce separate distributions for membership
and latent activity.

\subsection{Distribution of the Membership Vectors}

Conditional on the population parameters, membership vectors are assumed
independent and follow a scaled Dirichlet distribution:
\[
\boldsymbol{\tau}_i\mid\mathbf{a},\boldsymbol{\rho}
\sim
\operatorname{SD}_K(\mathbf{a},\boldsymbol{\rho}),
\qquad
a_k>0,\quad \rho_k>0.
\]
A useful representation is
\[
Y_{ik}\sim\operatorname{Gamma}(a_k,1),
\qquad
\tau_{ik}
=
\frac{\rho_kY_{ik}}
{\sum_{\ell=1}^{K}\rho_\ell Y_{i\ell}},
\]
where the $Y_{ik}$'s are mutually independent and Gamma distributions
use the shape-rate parameterisation.\\

Writing $a_+=\sum_{k=1}^{K}a_k$, the density is
\begin{equation}
f_{\mathrm{SD}}
(\boldsymbol{\tau}_i\mid\mathbf{a},\boldsymbol{\rho})
=
\frac{\Gamma(a_+)}
{\prod_{k=1}^{K}\Gamma(a_k)}
\left(\prod_{k=1}^{K}\rho_k^{-a_k}\right)
\frac{\prod_{k=1}^{K}\tau_{ik}^{a_k-1}}
{\left(\sum_{k=1}^{K}\tau_{ik}/\rho_k\right)^{a_+}}.
\nonumber
\end{equation}

The parameters $\mathbf{a}$ and $\boldsymbol{\rho}$ jointly determine
the population distribution of memberships. Relative scales allow
additional flexibility beyond the ordinary Dirichlet distribution,
which is recovered when all $\rho_k$ are equal
\citep{Ng2011}. Multiplying every $\rho_k$ by the same positive constant
leaves the distribution unchanged, so a scale constraint is required,
such as $\rho_K=1$.\\

The membership distribution describes variation in profile composition
across observations. It serves a different purpose from the activity
multiplier, which changes the expected overall count level conditional
on an observation's membership.
\subsection{Conditional Model for the Observed Data}

Let \(\lambda_{kj}>0\) denote the intensity of count feature \(j\) for latent profile \(k\), where \(k=1,\ldots,K\) and \(j=1,\ldots,J\). The vector \(\boldsymbol{\lambda}_k=(\lambda_{k1},\ldots,\lambda_{kJ})^{\top}\) describes the expected feature pattern of profile \(k\). Conditional on the membership vector \(\boldsymbol{\tau}_i\), the profile intensities are combined through a weighted geometric mean, as in \citet{Seri2025}:
\begin{equation}
\mu_{ij}
=\exp\left\{\sum_{k=1}^{K}\tau_{ik}\log(\lambda_{kj})\right\}
=\prod_{k=1}^{K}\lambda_{kj}^{\tau_{ik}},
\qquad
\sum_{k=1}^{K}\tau_{ik}=1.
\nonumber
\end{equation}

Observations may differ in the time or opportunity available for events to occur. Let \(e_i>0\) be a known exposure measure. The exposure-adjusted mean is
\begin{equation}
\mu_{ij}^{*}=e_i\mu_{ij},
\qquad
\log(\mu_{ij}^{*})
=\log(e_i)+\sum_{k=1}^{K}\tau_{ik}\log(\lambda_{kj}).
\nonumber
\end{equation}
Thus, \(\log(e_i)\) is a known offset and \(\lambda_{kj}\) is an intensity per unit of exposure. Exposure is observed and is not estimated as a model parameter.\\

The ordinary exposure-adjusted model assumes
\begin{equation}
X_{ij}\mid\boldsymbol{\tau}_i,e_i,\boldsymbol{\lambda}
\sim\operatorname{Poisson}(\mu_{ij}^{*}),
\nonumber
\end{equation}
where \(\boldsymbol{\lambda}\) collects the profile intensities. Assuming conditional independence across features, its joint probability mass function is
\begin{equation}
f_{\mathrm P}(\mathbf{x}_i\mid\boldsymbol{\tau}_i,e_i,\boldsymbol{\lambda})
=\prod_{j=1}^{J}
\frac{(\mu_{ij}^{*})^{x_{ij}}\exp(-\mu_{ij}^{*})}{x_{ij}!}.
\nonumber
\end{equation}

\subsection{Latent Activity Extensions}

\subsubsection{Separating Activity from Profile Membership}

Known exposure does not necessarily explain all differences in overall activity. An observation may have unusually high or low counts across several features relative to its exposure and membership. If profiles differ in their overall count levels, the ordinary model may accommodate this difference by shifting membership towards a higher- or lower-intensity profile. This can make an observation with the relative pattern of one profile appear to have mixed membership.\\

We introduce a positive, observation-specific activity multiplier to provide a separate explanation for these differences. Let \(U_i\) denote a generic multiplier; its distribution will distinguish the three extensions below. Conditional on \(U_i\), the count model is
\begin{equation}
X_{ij}\mid\boldsymbol{\tau}_i,U_i,e_i,\boldsymbol{\lambda}
\sim\operatorname{Poisson}(U_i\mu_{ij}^{*}),
\nonumber
\end{equation}
with conditional independence across features. Consequently,
\begin{equation}
f(\mathbf{x}_i\mid\boldsymbol{\tau}_i,U_i,e_i,\boldsymbol{\lambda})
=\prod_{j=1}^{J}
\frac{(U_i\mu_{ij}^{*})^{x_{ij}}\exp(-U_i\mu_{ij}^{*})}{x_{ij}!}.
\label{eq:contaminated_pm_conditional_density}
\end{equation}

The same multiplier applies to all features of observation \(i\). It therefore changes their expected overall level while preserving their relative expected pattern. In particular, for \(j\neq\ell\), $\frac{U_i\mu_{ij}^{*}}{U_i\mu_{i\ell}^{*}}
=\frac{\mu_{ij}^{*}}{\mu_{i\ell}^{*}}$. The multiplier is latent and represents activity variation remaining after the known exposure adjustment. Throughout, activity variables are assumed independent across observations and independent of the membership vectors.\\

For example, suppose two profiles have expected shots, passes and tackles per ten minutes of
\[
\boldsymbol{\lambda}_A=(2,10,2),
\qquad
\boldsymbol{\lambda}_B=(8,30,8).
\]
A player observed for twenty minutes has \(e_i=2\). Full membership in Profile A gives expected counts of \((4,20,4)\). If the observed counts are \((8,40,8)\), a multiplier of two gives this expected pattern while retaining full membership in A. Without an activity multiplier, a 50-50 membership in A and B gives expected counts of approximately \((8,34.6,8)\), substantially closer to the observations than \((4,20,4)\)\footnote{With \(\tau_{iA}=\tau_{iB}=0.5\) and \(e_i=2\), the exposure-adjusted means are \(\mu_{ij}^{*}=2\sqrt{\lambda_{Aj}\lambda_{Bj}}\). Hence \(\boldsymbol{\mu}_i^{*}=(2\sqrt{2\cdot8},2\sqrt{10\cdot30},2\sqrt{2\cdot8})\approx(8,34.6,8)\). Full membership in A with a multiplier of two instead gives \(2\cdot2(2,10,2)=(8,40,8)\).}. The ordinary model may therefore use mixed membership to explain higher activity. Had the player instead been observed for forty minutes, \(e_i=4\) would already explain \((8,40,8)\) under Profile A, with a multiplier of one.

\subsubsection{Three-State Latent Activity}

A simple representation distinguishes three expected activity levels: a reference level, a lower level and a higher level. This formulation is useful when a common reference state and occasional departures from it have a meaningful interpretation. Set \(U_i=S_i\), where
\begin{equation}
S_i=
\begin{cases}
s_L, & \text{with probability }\epsilon q,\\
1, & \text{with probability }1-\epsilon,\\
s_H, & \text{with probability }\epsilon(1-q),
\end{cases}
\qquad
0<s_L<1<s_H,\quad 0<\epsilon,q<1.
\nonumber
\end{equation}

The parameter \(\epsilon\) is the probability of leaving the reference state, and \(q\) is the share of departures assigned to the lower state. The values \(s_L\) and \(s_H\) describe the size of these changes relative to reference activity. For example, \(s_L=0.5\) and \(s_H=2\) imply half and double the reference expected counts, respectively, after accounting for membership and exposure.\\

Under this extension, \(\lambda_{kj}\) is the intensity per unit of exposure for a pure member of profile \(k\) in the reference state \(S_i=1\). The mean multiplier is
\begin{equation}
m_S=E[S_i]
=\epsilon q s_L+(1-\epsilon)+\epsilon(1-q)s_H,
\nonumber
\end{equation}
which need not equal one. The corresponding intensity averaged across activity states is therefore \(m_S\lambda_{kj}\). Write
\[
v_S=\operatorname{Var}(S_i)
=\epsilon q s_L^2+(1-\epsilon)+\epsilon(1-q)s_H^2-m_S^2.
\]

Integrating out \(S_i\) gives a mixture of three joint Poisson probability mass functions:
\begin{equation}
\begin{aligned}
f_{\mathrm S}(\mathbf{x}_i\mid\boldsymbol{\tau}_i,e_i,\boldsymbol{\lambda},
\epsilon,q,s_L,s_H)
&=\epsilon q\,f(\mathbf{x}_i\mid\boldsymbol{\tau}_i,s_L,e_i,\boldsymbol{\lambda})\\
&\quad+(1-\epsilon)f(\mathbf{x}_i\mid\boldsymbol{\tau}_i,1,e_i,\boldsymbol{\lambda})\\
&\quad+\epsilon(1-q)f(\mathbf{x}_i\mid\boldsymbol{\tau}_i,s_H,e_i,\boldsymbol{\lambda}),
\end{aligned}
\nonumber
\end{equation}
where each component uses Equation~\eqref{eq:contaminated_pm_conditional_density}. This permits direct evaluation of the likelihood without sampling the activity states.

\paragraph{Posterior activity.}

The mixture above also allows the activity of each observation to be
summarised after fitting. For fixed membership and parameter values,
write \(f_L,f_R,f_H\) for its three joint Poisson component
probabilities, and \(f_{\mathrm S}\) for their weighted sum.
By Bayes' theorem, the conditional probabilities of low, reference,
and high activity are
\[
r_{iL}=\frac{\epsilon q f_L}{f_{\mathrm S}},
\qquad
r_{iR}=\frac{(1-\epsilon)f_R}{f_{\mathrm S}},
\qquad
r_{iH}=\frac{\epsilon(1-q)f_H}{f_{\mathrm S}}.
\]
Each probability, $r_{iz} =
\Pr\!\left(
S_i=s_z
\mid
\mathbf x_i,\boldsymbol\tau_i,e_i,
\boldsymbol\lambda,\epsilon,q,s_L,s_H
\right)$ for $z \in \{L,R,H\}$ with $s_R = 1$, is therefore the corresponding component's
contribution to the mixture divided by the total mixture probability.\\

The conditional mean activity multiplier is their weighted average:
\begin{equation}
m_i
=
E[S_i\mid\mathbf x_i,\boldsymbol\tau_i,e_i,
\boldsymbol\lambda,\epsilon,q,s_L,s_H]
=
r_{iL}s_L+r_{iR}+r_{iH}s_H.
\nonumber
\end{equation}

These calculations are repeated at each retained MCMC draw.
With \(B\) draws pooled across chains, the posterior state
probabilities and mean activity multiplier are approximated by
\begin{equation}
\begin{aligned}
 \Pr(S_i=s_z\mid\mathbf X,\mathbf e)
& \approx \widehat p_{iz} =\frac{1}{B}\sum_{b=1}^{B}r_{iz}^{(b)},
\qquad z\in\{L,R,H\},\\
E[S_i\mid\mathbf X,\mathbf e]
&\approx\frac{1}{B}\sum_{b=1}^{B}m_i^{(b)},
\end{aligned}
\nonumber
\end{equation}
where \(m_i^{(b)}\) is calculated using the probabilities and multiplier
values from draw \(b\). The posterior probabilities describe uncertainty about the activity
state, that is, the probability indicates how strongly the observation is associated
with the state. The posterior mean, however, summarises the activity level relative
to one. For example, a mean
of \(1.10\) represents an average activity level \(10\%\) above
reference, while a mean of \(0.90\) represents a level \(10\%\) below
reference, after accounting for membership and exposure.\\

Restricting departures to two levels may, however, be too strong
when activity varies continuously.\\

\subsubsection{Shared Gamma Activity}

To allow continuous variation, set \(U_i=V_i\), with
\begin{equation}
V_i\sim\operatorname{Gamma}(\phi,\phi),
\qquad \phi>0,
\nonumber
\end{equation}
using the shape-rate parameterisation. Setting shape and rate equal gives
\[
E[V_i]=1,
\qquad
\operatorname{Var}(V_i)=\frac{1}{\phi}.
\]
Smaller \(\phi\) permits greater activity variation. As \(\phi\to\infty\), the multiplier concentrates at one and the ordinary Poisson model is approached.\\

The restriction of setting the mean to $1$ fixes the overall scale. Without it, increasing the average multiplier could be offset by reducing all profile intensities.\footnote{For any \(c>0\), let \(\widetilde V_i=cV_i\) and \(\widetilde\lambda_{kj}=\lambda_{kj}/c\). Since \(\sum_k\tau_{ik}=1\), \(e_i\widetilde V_i\prod_k\widetilde\lambda_{kj}^{\tau_{ik}}=e_i(cV_i)c^{-\sum_k\tau_{ik}}\prod_k\lambda_{kj}^{\tau_{ik}}=e_iV_i\prod_k\lambda_{kj}^{\tau_{ik}}\). Thus the conditional means are unchanged by this rescaling. Fixing the mean of the multiplier rules out this common scale ambiguity.} It also means that \(\lambda_{kj}\) is the profile intensity per unit of exposure averaged over activity.\\

The Gamma distribution is convenient because its mixture with a Poisson distribution has a closed form. For each feature, integrating out \(V_i\) gives
\begin{equation}
X_{ij}\mid\boldsymbol{\tau}_i,e_i,\boldsymbol{\lambda},\phi
\sim\operatorname{NegativeBinomial}(\mu_{ij}^{*},\phi),
\nonumber
\end{equation}
where the negative binomial is parameterised by its mean and size. Its moments are
\begin{equation}
\begin{aligned}
E[X_{ij}\mid\boldsymbol{\tau}_i,e_i,\boldsymbol{\lambda},\phi]
&=\mu_{ij}^{*},\\
\operatorname{Var}[X_{ij}\mid\boldsymbol{\tau}_i,e_i,\boldsymbol{\lambda},\phi]
&=\mu_{ij}^{*}+\frac{(\mu_{ij}^{*})^2}{\phi}.
\end{aligned}
\nonumber
\end{equation}
The additional term allows greater variance than under Poisson while preserving the expected count.\\

Because all features share \(V_i\), their marginal counts are dependent. The joint likelihood must account for this shared multiplier. Let \(t_i=\sum_jx_{ij}\) and \(b_i=\sum_j\mu_{ij}^{*}\). Integrating out \(V_i\) gives
\begin{equation}
f_{\mathrm G}(\mathbf{x}_i\mid\boldsymbol{\tau}_i,e_i,\boldsymbol{\lambda},\phi)
=\frac{\Gamma(\phi+t_i)}{\Gamma(\phi)}
\frac{\phi^{\phi}}{(\phi+b_i)^{\phi+t_i}}
\prod_{j=1}^{J}\frac{(\mu_{ij}^{*})^{x_{ij}}}{x_{ij}!}.
\nonumber
\end{equation}
This expression can be evaluated during MCMC without separately sampling every \(V_i\).\\

The joint distribution also has a useful interpretation in terms
of the total count and its allocation across features. Conditional
on membership, exposure, and model parameters,
\[
\begin{aligned}
T_i=\sum_{j=1}^{J}X_{ij}
&\sim\operatorname{NegativeBinomial}(b_i,\phi),\\
\mathbf X_i\mid T_i=t_i
&\sim\operatorname{Multinomial}\left(
t_i,\left\{\frac{\mu_{ij}^{*}}{b_i}\right\}_{j=1}^{J}
\right).
\end{aligned}
\]
The joint probability is therefore the negative binomial probability
of the total count multiplied by the multinomial probability of its
allocation across features. Although each feature has a negative
binomial marginal distribution, their joint probability is not the
product of these marginals because they share the same multiplier.

\paragraph{Posterior activity.}

The activity multiplier can also be summarised after fitting.
For fixed membership and parameter values, combining the Poisson
likelihood with the Gamma distribution gives
\begin{equation}
V_i\mid\mathbf x_i,\boldsymbol\tau_i,e_i,
\boldsymbol\lambda,\phi
\sim
\operatorname{Gamma}(\phi+t_i,\phi+b_i),
\nonumber
\end{equation}
using the shape-rate parameterisation. Thus, its conditional mean is
\begin{equation}
m_i
=
E[V_i\mid\mathbf x_i,\boldsymbol\tau_i,e_i,
\boldsymbol\lambda,\phi]
=
\frac{\phi+t_i}{\phi+b_i}.
\nonumber
\end{equation}
These calculations are repeated at each retained MCMC draw.
With \(B\) draws pooled across chains, the posterior mean activity
multiplier is approximated by
\begin{equation}
E[V_i\mid\mathbf X,\mathbf e]
\approx
\frac{1}{B}\sum_{b=1}^{B}m_i^{(b)}
=
\frac{1}{B}\sum_{b=1}^{B}
\frac{\phi^{(b)}+t_i}
     {\phi^{(b)}+b_i^{(b)}}.
\nonumber
\end{equation}
Here, \(b_i^{(b)}\) is calculated using the memberships and profile
intensities from draw \(b\).\\

Posterior probabilities can be obtained from the same conditional
Gamma distributions. Let \(F_i^{(b)}(v)\) denote the cumulative
distribution function of
\(\operatorname{Gamma}(\phi^{(b)}+t_i,
\phi^{(b)}+b_i^{(b)})\), evaluated at \(v\).
The probabilities of activity below or above one are approximated by
\begin{equation}
\begin{aligned}
\Pr(V_i<1\mid\mathbf X,\mathbf e)
&\approx
\frac{1}{B}\sum_{b=1}^{B}F_i^{(b)}(1),\\
\Pr(V_i>1\mid\mathbf X,\mathbf e)
&\approx
\frac{1}{B}\sum_{b=1}^{B}
\left[1-F_i^{(b)}(1)\right].
\end{aligned}
\nonumber
\end{equation}

Because the multiplier is continuous,
\(\Pr(V_i=1\mid\mathbf X,\mathbf e)=0\).
Activity close to the baseline can instead be assessed using a
specified tolerance. For example, the probability of activity
within \(5\%\) of one is
\begin{equation}
\Pr(0.95\leq V_i\leq1.05\mid\mathbf X,\mathbf e)
\approx
\frac{1}{B}\sum_{b=1}^{B}
\left[
F_i^{(b)}(1.05)-F_i^{(b)}(0.95)
\right].
\nonumber
\end{equation}
The posterior mean summarises the estimated activity multiplier.
A value of \(1.10\) represents a \(10\%\) increase relative to
the exposure-adjusted means \(\mu_{ij}^{*}\), across all features, while \(0.90\) represents a level \(10\%\)
below it. The posterior probabilities describe uncertainty about
the direction and size of that adjustment.\\

Posterior uncertainty can also be summarised using a \(95\%\)
equal-tailed credible interval. First, the conditional Gamma CDFs
are averaged across retained draws to approximate the posterior CDF: $\widehat F_i(v)
=
\frac{1}{B}\sum_{b=1}^{B}F_i^{(b)}(v).$ The interval endpoints \(L_i\) and \(U_i\) are then found numerically
by solving $\widehat F_i(L_i)=0.025$ and $
\widehat F_i(U_i)=0.975$. Thus, \([L_i,U_i]\) contains approximately \(95\%\) of the posterior
probability for \(V_i\), with \(2.5\%\) below and \(2.5\%\) above
the interval.

\subsubsection{Reference-State and Continuous Activity}

The three-state model assigns an explicit probability to reference activity but restricts departures to two levels. The Gamma model allows continuous variation across the population. To retain a reference group while allowing continuous departures, set \(U_i=W_i\) and introduce independent variables
\[
A_i\sim\operatorname{Bernoulli}(\epsilon),
\qquad
G_i\sim\operatorname{Gamma}(\phi,\phi),
\qquad
0\leq\epsilon\leq1,\quad\phi>0.
\]
Define
\begin{equation}
W_i=
\begin{cases}
1, & A_i=0,\\
G_i, & A_i=1.
\end{cases}
\nonumber
\end{equation}
The multiplier therefore has a point mass at one, with probability \(1-\epsilon\), and a continuous Gamma component, with probability \(\epsilon\).\\

Here, \(\epsilon\) describes the prevalence of the component with additional activity variation, while \(1/\phi\) describes the variance within that component. A small \(\epsilon\) and small \(\phi\) represent substantial variation concentrated in a small group. An \(\epsilon\) close to one instead represents continuous variation across most observations. Membership in the Gamma component does not necessarily imply extreme activity, since \(G_i\) can be close to one. Observations in the reference component still exhibit Poisson variation.\\

Since both components have mean one,
\begin{equation}
E[W_i]=1,
\qquad
\operatorname{Var}(W_i)=\frac{\epsilon}{\phi}.
\nonumber
\end{equation}
Thus, \(\lambda_{kj}\) describes both the reference-state intensity and the intensity averaged over activity. Integrating out \(W_i\) gives
\begin{equation}
\begin{aligned}
E[X_{ij}\mid\boldsymbol{\tau}_i,e_i,\boldsymbol{\lambda},\epsilon,\phi]
&=\mu_{ij}^{*},\\
\operatorname{Var}[X_{ij}\mid\boldsymbol{\tau}_i,e_i,\boldsymbol{\lambda},\epsilon,\phi]
&=\mu_{ij}^{*}+\frac{\epsilon}{\phi}(\mu_{ij}^{*})^2.
\end{aligned}
\nonumber
\end{equation}

The integrated joint likelihood is
\begin{equation}
\begin{aligned}
f_{\mathrm W}(\mathbf{x}_i\mid\boldsymbol{\tau}_i,e_i,\boldsymbol{\lambda},\epsilon,\phi)
&=(1-\epsilon)f_{\mathrm P}(\mathbf{x}_i\mid\boldsymbol{\tau}_i,e_i,\boldsymbol{\lambda})\\
&\quad+\epsilon f_{\mathrm G}(\mathbf{x}_i\mid\boldsymbol{\tau}_i,e_i,\boldsymbol{\lambda},\phi).
\end{aligned}
\nonumber
\end{equation}
At \(\epsilon=0\), this reduces to the ordinary Poisson model; at \(\epsilon=1\), it reduces to shared Gamma activity. Both \(A_i\) and \(G_i\) can therefore be integrated out when evaluating the likelihood.

\paragraph{Posterior activity.}

The mixture above allows each observation's probability of reference
activity to be calculated after fitting. For fixed memberships and
parameters, write \(f_{\mathrm P}\), \(f_{\mathrm G}\), and
\(f_{\mathrm W}\) for the corresponding joint probabilities given
above. By Bayes' theorem, the conditional probability of belonging
to the Gamma component is
\[
r_i
=
\Pr(A_i=1\mid\mathbf x_i,\boldsymbol\tau_i,e_i,
\boldsymbol\lambda,\epsilon,\phi)
=
\frac{\epsilon f_{\mathrm G}}{f_{\mathrm W}}.
\]
The reference-component probability is therefore \(1-r_i\).
Since the Gamma component is continuous, it assigns zero probability
to exactly one. Thus, \(1-r_i\) is also the conditional probability
that \(W_i=1\).\\

Within the Gamma component, the conditional distribution is
\[
W_i\mid A_i=1,\mathbf x_i,\boldsymbol\tau_i,e_i,
\boldsymbol\lambda,\epsilon,\phi
\sim
\operatorname{Gamma}(\phi+t_i,\phi+b_i),
\]
using shape--rate parameterisation, where
\(t_i=\sum_jx_{ij}\) and \(b_i=\sum_j\mu_{ij}^{*}\).
Its mean is \((\phi+t_i)/(\phi+b_i)\). Weighting the reference
and Gamma component means gives
\[
m_i
=
E[W_i\mid\mathbf x_i,\boldsymbol\tau_i,e_i,
\boldsymbol\lambda,\epsilon,\phi]
=
(1-r_i)+r_i\frac{\phi+t_i}{\phi+b_i}.
\]

These calculations are repeated at each retained MCMC draw.
With \(B\) draws pooled across chains, the posterior reference
probability and mean multiplier are approximated by
\[
\begin{aligned}
\Pr(W_i=1\mid\mathbf X,\mathbf e)
&\approx
\frac1B\sum_{b=1}^{B}(1-r_i^{(b)}),\\
E[W_i\mid\mathbf X,\mathbf e]
&\approx
\frac1B\sum_{b=1}^{B}m_i^{(b)}.
\end{aligned}
\]
The reference probability describes how strongly the observation
is associated with reference activity. The posterior mean summarises
the activity multiplier: a value of \(1.10\), for example,
represents a \(10\%\) increase relative to the exposure-adjusted
means \(\mu_{ij}^{*}\).\\

The probability of Gamma-component membership can also be separated
into activity below and above one. Let \(F_i^{(b)}(v)\) denote the CDF of the conditional Gamma distribution at draw $b$,
\(\operatorname{Gamma}(\phi^{(b)}+t_i,
\phi^{(b)}+b_i^{(b)})\), evaluated at \(v\). Then
\[
\begin{aligned}
\Pr(W_i<1\mid\mathbf X,\mathbf e)
&\approx
\frac1B\sum_{b=1}^{B}
r_i^{(b)}F_i^{(b)}(1),\\
\Pr(W_i>1\mid\mathbf X,\mathbf e)
&\approx
\frac1B\sum_{b=1}^{B}
r_i^{(b)}\left[1-F_i^{(b)}(1)\right].
\end{aligned}
\]
Together with the reference probability, these probabilities sum
to one. \\

Posterior uncertainty can also be summarised using a \(95\%\)
equal-tailed credible interval. The posterior CDF must include
both the reference point mass at one and the continuous Gamma
component:
\[
\widehat F_{W_i}(w)
=
\frac1B\sum_{b=1}^{B}
\left[
(1-r_i^{(b)})\mathbf1\{w\geq1\}
+r_i^{(b)}F_i^{(b)}(w)
\right],
\]
where \(\mathbf1\{w\geq1\}\) equals one when \(w\geq1\)
and zero otherwise. The interval endpoints are the posterior
\(2.5\%\) and \(97.5\%\) quantiles:
\[
\begin{aligned}
L_i&=\inf\{w:\widehat F_{W_i}(w)\geq0.025\},\\
U_i&=\inf\{w:\widehat F_{W_i}(w)\geq0.975\}.
\end{aligned}
\]
These are the smallest values at which the posterior CDF reaches
or exceeds the corresponding probability levels. Unlike the
continuous shared Gamma posterior, this CDF jumps at one. Consequently, the interval can contain more than \(95\%\) of
the posterior probability and may collapse to \([1,1]\) when
both quantiles fall within that jump. Such an interval reflects
a high posterior probability of reference activity, while
allowing some probability of departure. The endpoints are found numerically, with an endpoint set to one
whenever its target probability falls within the CDF's jump at
the reference value.

\subsubsection{Comparison and Interpretation}

All three extensions use a multiplier shared across features. They consequently represent coordinated activity changes and induce dependence after that multiplier is integrated out. With membership, exposure and all model parameters held fixed, the common count moments are
\begin{equation}
\begin{aligned}
E[X_{ij}]&=\mu_{ij}^{*}E[U_i],\\
\operatorname{Var}(X_{ij})
&=\mu_{ij}^{*}E[U_i]+(\mu_{ij}^{*})^2\operatorname{Var}(U_i),\\
\operatorname{Cov}(X_{ij},X_{i\ell})
&=\mu_{ij}^{*}\mu_{i\ell}^{*}\operatorname{Var}(U_i),\qquad j\neq\ell.
\end{aligned}
\label{eq:shared_activity_general_moments}
\end{equation}
These expressions follow from the laws of total expectation, variance and covariance\footnote{All moments are conditional on membership, exposure, and fixed model parameters, with \(j\neq\ell\) for the covariance. The law of total variance gives
\[
\begin{aligned}
\operatorname{Var}(X_{ij})
&=E[\operatorname{Var}(X_{ij}\mid U_i)]
  +\operatorname{Var}(E[X_{ij}\mid U_i])\\
&=\mu_{ij}^{*}E[U_i]
  +(\mu_{ij}^{*})^2\operatorname{Var}(U_i).
\end{aligned}
\]
Similarly, the law of total covariance gives
\[
\begin{aligned}
\operatorname{Cov}(X_{ij},X_{i\ell})
&=E[\operatorname{Cov}(X_{ij},X_{i\ell}\mid U_i)]\\
&\quad+\operatorname{Cov}(E[X_{ij}\mid U_i],
                         E[X_{i\ell}\mid U_i])\\
&=\mu_{ij}^{*}\mu_{i\ell}^{*}\operatorname{Var}(U_i).
\end{aligned}
\]
The first covariance term is zero because the features are independent given the shared multiplier. The remaining term is non-negative.}. Table~\ref{tab:activity_model_comparison} summarises the distributional assumptions. Three-state activity provides separate low, reference and high levels. Shared Gamma activity represents continuous variation without an explicit reference group. Reference-plus-Gamma activity retains that group while allowing continuous variation elsewhere. Its purpose is therefore to distinguish the prevalence of additional activity variation from its magnitude, rather than only to increase count variance.

\begin{table}[H]
\centering
\begin{threeparttable}
\small
\setlength{\tabcolsep}{4pt}
\begin{tabular}{@{}>{\raggedright\arraybackslash}p{0.19\textwidth}>{\raggedright\arraybackslash}p{0.24\textwidth}>{\raggedright\arraybackslash}p{0.24\textwidth}>{\raggedright\arraybackslash}p{0.24\textwidth}@{}}
\hline
& \textbf{Three-state}
& \textbf{Shared Gamma}
& \textbf{Reference + Gamma}\\
\hline
Multiplier & \(S_i\) & \(V_i\) & \(W_i\)\\[3pt]
Activity distribution
& Three expected activity levels
& Continuous Gamma variation
& Reference value plus continuous Gamma variation\\[3pt]
Probability of multiplier one
& \(1-\epsilon\)
& \(0\)
& \(1-\epsilon\)\\[3pt]
Activity parameters
& \(\epsilon,q,s_L,s_H\)
& \(\phi\)
& \(\epsilon,\phi\)\\[3pt]
Mean multiplier
& \(m_S\)
& \(1\)
& \(1\)\\[3pt]
Multiplier variance
& \(v_S\)
& \(1/\phi\)
& \(\epsilon/\phi\)\\[3pt]
Meaning of \(\lambda_{kj}\)
& Reference-state intensity
& Intensity averaged over activity
& Reference-state and average intensity\\
\hline
\end{tabular}
\begin{tablenotes}[flushleft]
\footnotesize
\item[] Every multiplier is shared across the features of one observation. The quantities \(m_S\) and \(v_S\) are defined in the three-state subsection. Count means, variances and covariances follow by substituting these multiplier moments into Equation~\eqref{eq:shared_activity_general_moments}. Profile intensities are per unit of exposure and refer to pure membership in profile \(k\).
\end{tablenotes}
\end{threeparttable}
\caption{Comparison of the latent activity extensions.}
\label{tab:activity_model_comparison}
\label{tab:latent_activity_vs_nb}
\end{table}
\subsection{Joint Model}

Let $\mathcal{M}$ denote the chosen count model and let
$\boldsymbol{\psi}_{\mathcal{M}}$ collect its activity parameters.
These are absent under Poisson, equal to
$(\epsilon,q,s_L,s_H)$ under three-state activity, $\phi$ under shared
Gamma activity, and $(\epsilon,\phi)$ under reference-plus-Gamma activity.\\

After integrating out the observation-specific activity multiplier,
the joint model for the counts and memberships is
\begin{equation}
\begin{aligned}
f_{\mathcal{M}}
(\mathbf{x}_i,\boldsymbol{\tau}_i
 \mid e_i,\boldsymbol{\theta}_{\mathcal{M}})
&=
f_{\mathcal{M}}
(\mathbf{x}_i\mid
 \boldsymbol{\tau}_i,e_i,\boldsymbol{\lambda},
 \boldsymbol{\psi}_{\mathcal{M}})\\
&\quad\times
f_{\mathrm{SD}}
(\boldsymbol{\tau}_i\mid\mathbf{a},\boldsymbol{\rho}),
\end{aligned}
\nonumber
\end{equation}
where
$\boldsymbol{\theta}_{\mathcal{M}}
=(\mathbf{a},\boldsymbol{\rho},\boldsymbol{\lambda},
\boldsymbol{\psi}_{\mathcal{M}})$ contains the global parameters.
The $\boldsymbol{\tau}_i$'s are observation-specific latent variables,
while exposure is treated as known.
\section{Bayesian Estimation}

For a fixed number of profiles $K$, estimation is based on the joint
posterior distribution of the global parameters and latent memberships.
Assuming observations are independent conditional on these quantities,
\[
p(\boldsymbol\theta_{\mathcal M},\boldsymbol\tau\mid\mathbf X,\mathbf e)
\propto p(\boldsymbol\theta_{\mathcal M})
\prod_{i=1}^{N}
\left[
f_{\mathcal M}(\mathbf x_i\mid\boldsymbol\tau_i,e_i,
\boldsymbol\lambda,\boldsymbol\psi_{\mathcal M})
f_{\mathrm{SD}}(\boldsymbol\tau_i\mid\mathbf a,\boldsymbol\rho)
\right].
\]

The posterior does not generally have a closed form, so it is
approximated using Markov chain Monte Carlo (MCMC). MCMC generates
a sequence of parameter and membership values whose distribution
approaches the posterior. Retained draws are used to estimate the posterior
means. The likelihood formulas already average over the possible activity multipliers. MCMC therefore estimates their distributional parameters without separately sampling an activity multiplier for each observation.\\

In the simulation experiments\footnote{For the $K=2$ simulation fits, independent priors were used:
$\log\lambda_{kj}\sim N(\log 6,1.6^2)$,
$a_k\sim\operatorname{Gamma}(2,1)$,
$\rho_2=1$, and
$\log\rho_1\sim N(0.64,0.8^2)$.
The activity precision had prior
$\phi\sim\operatorname{Gamma}(2,0.05)$.
For reference-plus-Gamma activity,
$\epsilon\sim\operatorname{Beta}(1,1)$.
For three-state activity, the probabilities
$(p_L,p_0,p_H)=(\epsilon q,1-\epsilon,\epsilon(1-q))$
had a $\operatorname{Dirichlet}(1,18,1)$ prior. Finally, priors were assigned as: $-\log s_L \sim \operatorname{Exp}(2)$ and $\log s_H \sim \operatorname{Exp}(2)$, where $2$ denotes the rate parameter.
Gamma priors use the shape-rate parameterisation.}, three chains were run for 10,000
iterations each. The first 5,000 iterations were discarded, and every
tenth remaining iteration was retained, giving 500 retained draws
per chain. Profile labels were aligned before calculating memberships
and intensities\footnote{For each retained MCMC draw \(s\), profile labels were reordered using the permutation
\(\pi_s=\arg\min_{\pi\in\mathcal P_K}\sum_{k=1}^{K}\sum_{j=1}^{J}
[\log(\lambda_{\pi(k)j}^{(s)})-\log(\lambda_{kj}^{\mathrm{true}})]^2\),
where \(\mathcal P_K\) contains all permutations of the profile labels. The same permutation was applied to the memberships before calculating posterior summaries. Generating values were used only for evaluation, not during MCMC.}.

\subsection{Predictive Assessment}

Predictive performance is assessed using observations excluded from
model fitting. Their membership vectors are unknown and are therefore
averaged over the fitted population membership distribution. Posterior
uncertainty in the global parameters is also included.\\

For a held-out observation $i$, the predictive probability is
approximated by
\begin{equation}
\begin{aligned}
\widehat{p}_{\mathcal{M}}
(\mathbf{x}_i\mid\mathbf{X}_{\mathrm{train}},\mathbf{e})
&=
\frac{1}{B}\sum_{b=1}^{B}
\int_{\Delta_{K-1}}
f_{\mathcal{M}}
(\mathbf{x}_i\mid
 \boldsymbol{\tau}_i,e_i,\boldsymbol{\lambda}^{(b)},
 \boldsymbol{\psi}_{\mathcal{M}}^{(b)})\\
&\qquad\qquad\times
f_{\mathrm{SD}}
(\boldsymbol{\tau}_i\mid
 \mathbf{a}^{(b)},\boldsymbol{\rho}^{(b)})
\,d\boldsymbol{\tau}_i,
\end{aligned}
\label{eq:joint_pred_prob}
\end{equation}
where $b$ indexes posterior parameter draws and
$\Delta_{K-1}$ denotes the membership simplex.
The activity multiplier has already been integrated out inside
$f_{\mathcal{M}}$\footnote{In the $K=2$ simulations, the membership
integral was evaluated using midpoint quadrature on equally spaced
quantiles of the fitted scaled Dirichlet distribution.
The calculation used 240 posterior global-parameter draws.
Quadrature began with 800 nodes and was refined by doubling the
number of nodes until successive log probabilities differed by less
than $0.005$, or the maximum of 12,800 nodes was reached.}.\\

The reported score is the average log predictive probability across
held-out count vectors. Each vector is scored jointly across its
features, and higher values indicate better prediction.
Probabilities are averaged over posterior draws before taking
logarithms.

\section{Simulation Study}
\subsection{Concentrated vs. Widespread Latent Activity}

This experiment examines whether allowing a reference activity group improves membership estimation and prediction when additional activity variation affects only some observations. It also assesses whether this flexibility remains useful when activity variation is widespread.

\subsubsection{Simulation Design}

Each dataset contained \(180\) training observations and \(60\) held-out observations, with \(K=2\) profiles and \(J=5\) count features. The generating profile intensities were $\boldsymbol{\lambda}_1=(2,12,3,8,2)$ and $
\boldsymbol{\lambda}_2=(9,3,10,2,12)$. Membership vectors followed a scaled Dirichlet distribution with
\(\mathbf a=(0.35,0.35)\) and \(\boldsymbol{\rho}=(0.8,1)\). Known exposures were sampled with equal probability from $e_i \in $ \(\{0.6,1,1.5\}\).\\

Counts were generated from $X_{ij}\mid\boldsymbol{\tau}_i,W_i,e_i, \boldsymbol{\lambda}
\sim
\operatorname{Poisson}\!\left(
e_iW_i\prod_{k=1}^{2}\lambda_{kj}^{\tau_{ik}}
\right)$, where \(W_i=1\) with probability \(1-\epsilon\), and otherwise followed a \(\operatorname{Gamma}(\phi,\phi)\) distribution. Four scenarios used \(\epsilon=0,0.2,0.5,1\). For the three scenarios with additional activity variation, \(\phi=\epsilon/0.09\), giving \(E[W_i]=1\) and \(\operatorname{Var}(W_i)=0.09\). This held the overall activity variance constant while changing its concentration across observations. Each scenario was repeated \(50\) times.\\

Each dataset was fitted using the ordinary Poisson, three-state latent activity, Gamma activity, and reference-plus-Gamma models. Estimation used three MCMC chains of \(10\,000\) iterations, discarding the first \(5\,000\) with a thinning of $10$. Profile labels were aligned with the generating profiles for evaluation.\\

Membership accuracy was measured using the average absolute difference between posterior mean memberships and their generating values. To assess incorrect mixed-membership classifications, an observation was considered nearly pure when its true membership satisfied $\max_k\tau_{ik}>0.9$.
It was classified as mixed when $\Pr\!\left(
\max_k\tau_{ik}<0.7
\mid\mathbf{X},\mathbf{e}
\right)>0.5$.\footnote{The posterior probability of mixed membership is estimated as the proportion of retained MCMC draws in which the largest membership component is below \(0.7\): $\widehat{\Pr}\!\left(
\max_k\tau_{ik}<0.7
\mid\mathbf{X},\mathbf{e}
\right)
=
\frac{1}{M}
\sum_{m=1}^{M}
\mathbf{1}\!\left\{
\max_k\tau_{ik}^{(m)}<0.7
\right\}$, where \(M\) is the number of retained draws and \(\mathbf{1}\{\cdot\}\) equals one when the condition holds and zero otherwise. For \(K=2\), this condition is equivalent to \(0.3<\tau_{i1}^{(m)}<0.7\), since \(\tau_{i2}^{(m)}=1-\tau_{i1}^{(m)}\). For example, if the condition holds in 900 of 1,500 retained
draws, the estimated probability is \(900/1{,}500=0.60\).
The observation is therefore classified as mixed because this
probability exceeds 0.5.}
A nearly pure observation meeting this classification rule was recorded as a false mixed-membership classification. To assess recognition of genuine mixed membership, an observation was considered genuinely mixed when its true membership satisfied \(\max_k\tau_{ik}<0.7\).\\

Predictive performance was measured using the average joint log predictive probability of the held-out count vectors, integrating over unknown memberships, activity multipliers, and posterior parameter uncertainty.

\subsubsection{Results}

Table~\ref{tab:activity_concentration} reports membership accuracy, false mixed-membership rates, recognition of genuinely mixed observations, and predictive performance across the four generating scenarios.

\begin{table}[H]
\centering
\small
\setlength{\tabcolsep}{4pt}
\begin{tabular}{lrrrr}
\hline
Generating scenario & Poisson & Three-state & Shared Gamma
& \shortstack{Reference\\+ Gamma}\\
\hline
\multicolumn{5}{l}{\textit{Mean absolute membership error}}\\[3pt]
No activity variation
& 0.0874 & 0.0875 & \textbf{0.0868} & 0.0871\\
\(\epsilon=0.2\)
& 0.1581 & 0.1005 & 0.0998 & \textbf{0.0957}\\
\(\epsilon=0.5\)
& 0.1428 & 0.0999 & 0.0972 & \textbf{0.0966}\\
\(\epsilon=1\)
& 0.1512 & 0.1050 & \textbf{0.1018} & 0.1020\\
\hline
\multicolumn{5}{l}{\textit{False mixed-membership rate (\%)}}\\[3pt]
No activity variation
& 2.22 & 2.16 & \textbf{2.00} & 2.06\\
\(\epsilon=0.2\)
& 24.27 & 4.05 & 3.74 & \textbf{2.95}\\
\(\epsilon=0.5\)
& 17.43 & 4.16 & 3.58 & \textbf{3.29}\\
\(\epsilon=1\)
& 19.96 & 4.95 & 4.16 & \textbf{4.01}\\
\hline
\multicolumn{5}{l}{\textit{Genuinely mixed observations recognised (\%)}}\\[3pt]
No activity variation
& \textbf{64.40} & \textbf{64.40} & 62.07 & 64.05\\
\(\epsilon=0.2\)
& \textbf{80.01} & 65.70 & 63.88 & 62.75\\
\(\epsilon=0.5\)
& \textbf{81.26} & 64.68 & 62.35 & 62.01\\
\(\epsilon=1\)
& \textbf{84.78} & 67.69 & 65.42 & 65.47\\
\hline
\multicolumn{5}{l}{\textit{Mean held-out joint log predictive probability}}\\[3pt]
No activity variation
& \(\mathbf{-11.743}\) & \(-11.746\) & \(-11.759\) & \(-11.748\)\\
\(\epsilon=0.2\)
& \(-12.605\) & \(-12.066\) & \(-12.187\) & \(\mathbf{-12.023}\)\\
\(\epsilon=0.5\)
& \(-12.636\) & \(-12.182\) & \(-12.191\) & \(\mathbf{-12.158}\)\\
\(\epsilon=1\)
& \(-12.673\) & \(-12.240\) & \(\mathbf{-12.215}\) & \(-12.217\)\\
\hline
\end{tabular}
\caption{Performance across the four generating scenarios.
Lower membership errors and false mixed-membership rates indicate better performance;
higher genuine mixed-membership recognition rates and predictive scores indicate better performance.
Classification rates are pooled across replications.}
\label{tab:activity_concentration}
\end{table}

In the absence of activity variation, all four models gave similar membership errors. Poisson achieved the highest predictive score, indicating that the additional activity components offered little benefit in this setting.\\

When activity variation was present, all three extensions reduced overall membership error and false mixed-membership classifications relative to Poisson. The reference-plus-Gamma model achieved the lowest membership error, lowest false mixed-membership rate, and highest predictive score when \(\epsilon=0.2\) or \(0.5\). Its predictive advantage over shared Gamma was greatest when \(\epsilon=0.2\). When \(\epsilon=1\), the two Gamma models performed similarly, suggesting that a separate reference group offered little additional benefit when every observation belonged to the variable activity component.\\

However, these improvements involved a trade-off. Poisson recognised a greater proportion of genuinely mixed observations in every scenario containing activity variation. For example, when \(\epsilon=0.2\), the reference-plus-Gamma model reduced the false mixed-membership rate from \(24.27\%\) to \(2.95\%\), but genuine mixed-membership recognition decreased from \(80.01\%\) to \(62.75\%\). Membership error within the genuinely mixed subgroup was also higher under the activity extensions than under Poisson. Thus, lower overall error did not imply improved inference for every type of observation.\\

These findings support including a reference activity group when additional variation is concentrated in a subset of observations. They also show why false mixed-membership rates must be considered alongside genuine mixed-membership recognition: avoiding artificial mixtures can come at the cost of missing actual mixtures. 

\subsection{Boundary Conditions and Robustness of the Activity Extensions}

The first experiment used profiles that emphasised different
features, so the relative count pattern provided information about
membership. We now examine how much the activity models rely on
that information. Sparse counts make the relative pattern harder
to observe, while nearly proportional profiles produce similar
relative patterns even when counts are plentiful. We also examine
whether the results depend on the assumed distribution of activity
by generating activity from lognormal and three-state distributions.

\subsubsection{Simulation Design}

Six scenarios were considered, with \(25\) replications per scenario. Each replication contained \(180\) training observations and \(60\) held-out observations, with \(K=2\) profiles and \(J=5\) count features. Membership vectors were generated from the scaled Dirichlet distribution with \(\mathbf{a}=(0.35,0.35)\) and \(\boldsymbol{\rho}=(0.8,1)\). The distinct generating profiles were $\boldsymbol{\lambda}_1=(2,12,3,8,2)$ and $
\boldsymbol{\lambda}_2=(9,3,10,2,12)$. Exposure, $e_i$, was sampled with equal probability from \(\{0.6,1,1.5\}\).\\

The first four scenarios used the reference-plus-Gamma activity mechanism, with variation affecting either a subset of observations (\(\epsilon=0.2\)) or all observations (\(\epsilon=1\)). For the two sparse-count scenarios, exposure was multiplied by \(0.32\). For the two nearly proportional-profile scenarios, the second profile was instead defined as
\[
\boldsymbol{\lambda}_2
=
\boldsymbol{\lambda}_1
\odot(1.9,2.05,1.95,2.1,1.9),
\]
where \(\odot\) denotes elementwise multiplication. These profiles therefore differed mainly in overall intensity.\\

The remaining scenarios used distinct profiles with either lognormal activity or three-state activity. The lognormal multiplier satisfied
\[
\log W_i\sim
N\!\left(-\frac{\log(1.09)}{2},\,\log(1.09)\right),
\]
while the three-state multiplier took values \((0.5,1,2)\) with probabilities \((0.12,0.82,0.06)\). Across all six scenarios, the generating activity multiplier had mean one and variance \(0.09\). For the reference-plus-Gamma scenarios, this was achieved by setting \(\phi=\epsilon/0.09\).\\

Each dataset was fitted using the Poisson, three-state, shared Gamma, and reference-plus-Gamma models. Membership accuracy, false mixed-membership rates, and held-out joint log predictive scores were evaluated using the same procedures as in the preceding experiment.

\subsubsection{Results}

Table~\ref{tab:activity_boundary} reports mean absolute membership errors. All three activity extensions improved overall accuracy relative to Poisson in both sparse-count scenarios. Reference-plus-Gamma had the lowest mean error when activity affected a subset, while shared Gamma had the lowest error when activity affected everyone. However, the differences between the two Gamma extensions were small.

\begin{table}[H]
\centering
\small
\setlength{\tabcolsep}{4pt}
\begin{tabular}{p{0.36\textwidth}rrrr}
\hline
Generating scenario
& Poisson
& \shortstack{Three-\\state}
& \shortstack{Shared\\Gamma}
& \shortstack{Reference\\+ Gamma}\\
\hline
Subset activity, sparse counts
& 0.1933 & 0.1769 & 0.1776 & \textbf{0.1761}\\
Widespread activity, sparse counts
& 0.1982 & 0.1845 & \textbf{0.1798} & 0.1813\\
Subset activity, nearly proportional profiles
& 0.2911 & \textbf{0.2623} & 0.3564 & 0.2895\\
Widespread activity, nearly proportional profiles
& \textbf{0.2729} & 0.2767 & 0.3426 & 0.3324\\
Lognormal activity, distinct profiles
& 0.1539 & 0.1031 & \textbf{0.0990} & 0.0995\\
Three-state activity, distinct profiles
& 0.1505 & \textbf{0.0953} & 0.0986 & 0.0962\\
\hline
\end{tabular}
\caption{Mean absolute membership errors in the boundary and robustness experiment. Lower values indicate greater accuracy. Bold values identify the lowest observed error in each scenario.}
\label{tab:activity_boundary}
\end{table}

Membership accuracy deteriorated substantially when the profiles were nearly proportional. In these settings, an increase in counts could be explained by either higher activity or membership in the higher-intensity profile.\footnote{For example, suppose
\(\boldsymbol{\lambda}_A=(2,10,2)\) and
\(\boldsymbol{\lambda}_B=(4,20,4)\), so Profile B has twice the intensity of Profile A but the same relative feature pattern. At exposure \(e_i=1\), full membership in Profile A with activity multiplier \(W_i=2\) gives expected counts \((4,20,4)\). Full membership in Profile B with \(W_i=1\) gives exactly the same expected counts. The conditional Poisson likelihood therefore cannot distinguish these explanations. When profiles are nearly proportional, their small differences in relative pattern provide some information, but separating activity from membership remains difficult.}
Reference-plus-Gamma offered little improvement over Poisson in the subset scenario and performed worse in the widespread scenario. Shared Gamma had the highest membership error in both settings.\\

Both Gamma extensions performed well under lognormal activity, with similar membership errors and predictive scores. This suggests that their usefulness was not restricted to a Gamma generating distribution. Under three-state activity, the three-state model had the highest predictive score, at \(-12.0773\), compared with \(-12.1006\) for reference-plus-Gamma and \(-12.1662\) for shared Gamma. Its membership error was also the lowest, although close to that of reference-plus-Gamma.\\

Table~\ref{tab:activity_boundary_classification} examines whether these results were accompanied by accurate mixed-membership classifications. It reports both the percentage of nearly pure observations incorrectly classified as mixed and the percentage of genuinely mixed observations correctly recognised.

\begin{table}[H]
\centering
\small
\setlength{\tabcolsep}{4pt}
\begin{tabular}{p{0.36\textwidth}rrrr}
\hline
Generating scenario
& Poisson
& \shortstack{Three-\\state}
& \shortstack{Shared\\Gamma}
& \shortstack{Reference\\+ Gamma}\\
\hline
\multicolumn{5}{l}{\textit{False mixed-membership rate (\%)}}\\[3pt]
Subset activity, sparse counts
& 28.24 & 17.40 & 17.48 & \textbf{16.53}\\
Widespread activity, sparse counts
& 32.89 & 22.30 & \textbf{18.15} & 19.52\\
Subset activity, nearly proportional profiles
& 65.95 & 34.63 & \textbf{0.21} & 15.86\\
Widespread activity, nearly proportional profiles
& 60.84 & 58.64 & \textbf{1.16} & 8.01\\
Lognormal activity, distinct profiles
& 21.05 & 3.57 & \textbf{2.87} & 2.99\\
Three-state activity, distinct profiles
& 18.40 & \textbf{3.57} & 4.44 & 3.70\\
\hline
\multicolumn{5}{l}{\textit{Genuinely mixed observations recognised (\%)}}\\[3pt]
Subset activity, sparse counts
& \textbf{69.75} & 56.74 & 55.94 & 54.00\\
Widespread activity, sparse counts
& \textbf{74.43} & 61.53 & 57.08 & 56.28\\
Subset activity, nearly proportional profiles
& \textbf{72.83} & 56.74 & 0.23 & 29.00\\
Widespread activity, nearly proportional profiles
& \textbf{73.86} & 69.98 & 0.91 & 10.27\\
Lognormal activity, distinct profiles
& \textbf{85.05} & 68.15 & 65.64 & 65.75\\
Three-state activity, distinct profiles
& \textbf{84.59} & 62.90 & 62.44 & 62.67\\
\hline
\end{tabular}
\caption{Mixed-membership classification in the boundary and robustness experiment. Lower false mixed-membership rates and higher genuine mixed-membership recognition rates indicate better performance. Rates are pooled across replications.}
\label{tab:activity_boundary_classification}
\end{table}

The activity extensions reduced false mixed-membership classifications in every scenario, but also recognised fewer genuine mixtures than Poisson. For example, under subset activity with sparse counts, reference-plus-Gamma reduced the false mixed-membership rate from \(28.24\%\) to \(16.53\%\), while genuine mixed-membership recognition decreased from \(69.75\%\) to \(54.00\%\). Thus, the improvement in overall membership accuracy involved a trade-off between avoiding artificial mixtures and recognising actual mixtures.\\

The nearly proportional scenarios demonstrate why a low false mixed-membership rate alone is insufficient evidence of accurate inference. Under subset activity, shared Gamma incorrectly classified only \(0.21\%\) of nearly pure observations as mixed, but recognised only \(0.23\%\) of genuinely mixed observations. This result, together with its high membership error, indicates that the model rarely classified observations as mixed rather than successfully distinguishing activity from membership. Conversely, Poisson recognised more genuine mixtures but also incorrectly classified many nearly pure observations as mixed.\\

Overall, the activity extensions performed best when profiles had distinguishable relative patterns, including under alternative activity distributions. Sparse counts weakened membership accuracy, while nearly proportional profiles made activity and membership difficult to separate. The classification results further show that lower overall error and fewer false mixtures do not guarantee better recognition of genuine mixtures. 

\subsection{Robustness to Feature-Specific Variation}
The preceding experiments assumed that, whenever extra activity
variation was present, at least part of it was shared across
features. A different problem arises if individual features vary
for their own reasons. For example, a player's shots may fluctuate
without a corresponding change in passes or tackles. We therefore
generate data with feature-specific variation and fit models that
allow only shared activity. This lets us ask two separate questions:
can a shared multiplier still improve prediction, and can the model
appear to find shared activity even when none was generated?

\subsubsection{Simulation Design}

Each scenario contained \(25\) simulated datasets, with \(180\) training observations and \(60\) held-out observations per dataset. The generating model contained two profiles and five count features, with profile intensities $\boldsymbol{\lambda}_1=(2,12,3,8,2)$ and $\boldsymbol{\lambda}_2=(9,3,10,2,12)$. Memberships followed the scaled Dirichlet distribution with
\(\mathbf a=(0.35,0.35)\) and \(\boldsymbol\rho=(0.8,1)\). Exposure values were sampled with equal probability from \(\{0.6,1,1.5\}\).\\

Counts were generated according to
\[
X_{ij}\mid\boldsymbol{\tau}_i,C_i,U_{ij},e_i,
\boldsymbol{\lambda}
\sim
\operatorname{Poisson}\!\left(\mu_{ij}^{*}C_iU_{ij}\right).
\]
Here, \(C_i\) was shared across all features of observation \(i\), whereas the \(U_{ij}\)'s were independent feature-specific multipliers. Both types of multiplier had mean one and were independent of the membership vectors.\\

Three scenarios were considered. The first contained only feature-specific variation, with \(C_i=1\) and
\(U_{ij}\sim\operatorname{Gamma}(\kappa,\kappa)\), where
\(\kappa=1/0.09\). The other two contained both shared and feature-specific variation. Their shared multiplier followed the reference-plus-Gamma specification,
\[
C_i=
\begin{cases}
1, & \text{with probability }1-\epsilon,\\
G_i,\quad G_i\sim\operatorname{Gamma}(\phi,\phi),
& \text{with probability }\epsilon.
\end{cases}
\]
Shared activity affected a subset of observations when
\(\epsilon=0.2\), and all observations when \(\epsilon=1\).
In both scenarios, \(\phi=\epsilon/0.045\), giving
\(\operatorname{Var}(C_i)=0.045\). The feature-specific multipliers were independently distributed as
\(U_{ij}\sim\operatorname{Gamma}(\kappa,\kappa)\), with
\(\kappa=1.045/0.045\), giving
\(\operatorname{Var}(U_{ij})=0.045/1.045\). Consequently,
\[
\operatorname{Var}(C_iU_{ij})
=
\operatorname{Var}(C_i)+\operatorname{Var}(U_{ij})
+\operatorname{Var}(C_i)\operatorname{Var}(U_{ij})
=
0.09
\]
in every scenario. This kept the overall amount of additional variation constant while changing how it was distributed across features.\\

The Poisson, three-state, shared Gamma, and reference-plus-Gamma models were fitted to every dataset. None included the feature-specific multipliers \(U_{ij}\), so the experiment assessed their performance under an omitted source of variation. Each fit used three MCMC chains of \(10{,}000\) iterations, discarding the first \(5{,}000\) and retaining every tenth remaining draw.\\

Performance was assessed using mean absolute membership error, false mixed-membership rates, recognition of genuinely mixed observations, and average held-out joint log predictive probability. 

\subsubsection{Results}
Table~\ref{tab:activity_structure} reports membership accuracy, false mixed-membership rates, recognition of genuinely mixed observations, and predictive performance across the three generating scenarios.
\begin{table}[H]
\centering
\small
\setlength{\tabcolsep}{4pt}
\begin{tabular}{lrrrr}
\hline
Outcome & Poisson & Three-state & Shared Gamma
& \shortstack{Reference\\+ Gamma}\\
\hline
\multicolumn{5}{l}{\textit{Feature-specific variation only}}\\
Membership error
& 0.1266 & 0.1195 & \textbf{0.1187} & 0.1194\\
False mixed (\%)
& 10.76 & 8.76 & \textbf{8.10} & 8.60\\
Genuine mixed recognised (\%)
& \textbf{74.09} & 69.29 & 69.06 & 69.06\\
Joint log predictive score
& -12.780 & -12.741 & \textbf{-12.733} & -12.734\\[3pt]
\multicolumn{5}{l}{\textit{Subset shared activity and feature-specific variation}}\\
Membership error
& 0.1481 & 0.1190 & 0.1135 & \textbf{0.1122}\\
False mixed (\%)
& 18.06 & 8.31 & 7.18 & \textbf{6.73}\\
Genuine mixed recognised (\%)
& \textbf{78.31} & 70.43 & 67.81 & 67.92\\
Joint log predictive score
& -12.928 & -12.622 & -12.619 & \textbf{-12.590}\\[3pt]
\multicolumn{5}{l}{\textit{Widespread shared activity and feature-specific variation}}\\
Membership error
& 0.1416 & 0.1114 & 0.1099 & \textbf{0.1086}\\
False mixed (\%)
& 15.66 & 6.48 & 6.60 & \textbf{5.94}\\
Genuine mixed recognised (\%)
& \textbf{81.39} & 68.84 & 68.15 & 67.12\\
Joint log predictive score
& -12.798 & -12.560 & -12.549 & \textbf{-12.547}\\
\hline
\end{tabular}
\caption{Performance under feature-specific and combined variation.
Lower membership errors and false mixed-membership rates are preferred;
higher recognition rates and predictive scores are preferred.}
\label{tab:activity_structure}
\end{table}

All three activity extensions reduced overall membership error relative to Poisson. The reference-plus-Gamma model had the lowest error in the two combined scenarios, although its differences from shared Gamma were small. Its predictive advantage over shared Gamma was clearer in the subset scenario.\\

These improvements involved a trade-off. The activity models reduced false mixed-membership classifications but also recognised fewer genuinely mixed observations. Membership error among genuinely mixed observations was higher under every activity extension than under Poisson. Thus, the improvement in overall accuracy did not apply equally to all observations.\\

The models frequently inferred shared variation\footnote{
Let \(H_i\) denote the shared activity multiplier in the fitted model.
For each retained posterior parameter draw \(s\), its distributional
mean \(m^{(s)}\) and variance \(v^{(s)}\) were calculated analytically,
giving \(\mathrm{CV}^{2(s)}=v^{(s)}/(m^{(s)})^2\).
Shared variation was classified as present when more than half
of these draws satisfied \(\mathrm{CV}^{2(s)}>0.01\).
This threshold corresponds to a standard deviation exceeding
\(10\%\) of the multiplier's mean.}
even when the generating process contained only independent
feature-specific variation. This occurred in \(76\%\), \(100\%\),
and \(88\%\) of replications for the three-state, shared Gamma,
and reference-plus-Gamma models, respectively. Therefore, an inferred shared activity component should not automatically be interpreted as evidence of coordinated activity across features.

\section{Application to Professional Call of Duty Players}
In the simulations, we knew each observation's true membership and
whether its counts had been affected by shared activity. Neither is
known for real players. We therefore use the application for two
purposes: to assess how well each model predicts counts for players
excluded from fitting, and to show what its estimates tell us about
a particular player. 

\subsection{Data and Model Fitting}

The application uses player statistics from the 2025 Call of
Duty League (CDL) season, obtained from \citet{BreakingPoint2025}.
Counts were aggregated separately for Online and LAN (Local Area
Network) matches, so each observation represents one player in
one setting. Players were retained if they appeared in at least
20 series across the season. This produced 96 observations from
48 players.\\

The dataset contains $J = 15$ count features across three game modes:
Hardpoint, Search and Destroy, and Control. Kills, deaths, and
assists are recorded separately for each mode. Search and Destroy
also contributes first bloods, first deaths, plants, defuses, and
clutch wins, while Control additionally contributes capture ticks.
Thus, each feature belongs to a particular game mode: for example,
planting and defusing counts arise only from Search and Destroy
maps, while capture ticks arise only from Control maps. Exposure was measured using the number
of maps played in the relevant game mode. Consequently, the
exposure-adjusted mean was $\mu_{ij}^{*}
=
e_{ij}
\prod_{k=1}^{K}\lambda_{kj}^{\tau_{ik}}$, where \(e_{ij}\) is the number of maps played, in the season, in the mode associated
with feature \(j\). Each profile intensity \(\lambda_{kj}\) therefore represents
the expected count per map of the relevant game mode for a
player belonging entirely to profile \(k\), with an activity
multiplier of one.\\

The number of profiles was investigated over \(K=2,\ldots,10\).
Predictive performance was assessed using five-fold
cross-validation, with both observations from each player assigned
to the same fold. This ensured that an excluded player's Online
and LAN observations were both omitted from model fitting. Predictive performance was assessed using the joint predictive
probability in Equation \eqref{eq:joint_pred_prob}, with exposures
\(\mathbf e_i=(e_{i1},\ldots,e_{iJ})\). Higher average log predictive probabilities
indicate better prediction.\\

For the player-level analysis, each activity model was refitted
to all 96 observations at its highest-scoring value of \(K\).
Three MCMC chains were used, each with 12,000 iterations.
The first 6,000 iterations were discarded and every tenth
remaining iteration was retained, giving 1,800 posterior draws
per fitted model.

\subsection{Predictive Comparison}

Table~\ref{tab:cod_predictive_comparison} reports the highest
calculated predictive score for each model. The three-state model
had the highest score at \(K=7\), followed closely by Poisson at
\(K=9\) and reference-plus-Gamma at \(K=8\). Shared Gamma had its
highest score at \(K=9\).

\begin{table}[H]
\centering
\small
\begin{tabular}{lrr}
\hline
Model & \(K\) & Mean joint log predictive probability\\
\hline
Poisson           & 9 & \(-60.420\)\\
Three-state       & 7 & \(\mathbf{-60.386}\)\\
Shared Gamma      & 9 & \(-60.620\)\\
Reference + Gamma & 8 & \(-60.421\)\\
\hline
\end{tabular}
\caption{Highest calculated cross-validation score for each model.
Higher values indicate better prediction.}
\label{tab:cod_predictive_comparison}
\end{table}

The differences between the leading models were small,
providing limited evidence of a clear predictive winner.

\subsection{Shotzzy: Online and LAN Memberships}

The player-level discussion focuses on CDL pro Shotzzy, whose observations
cover 29 Online series and 21 LAN series. His Online observation
contains 45 Hardpoint, 37 Search and Destroy, and 29 Control maps.
The corresponding LAN exposures are 33, 26, and 22 maps.\\

Some observed rates differed between settings. For example, Shotzzy recorded approximately \(28.71\) Hardpoint kills per map
Online and \(26.94\) on LAN. His Search and Destroy planting rates
were approximately \(0.70\) and \(0.58\) per map, respectively.
The models examine these differences through both profile
memberships and shared activity.\\

Table~\ref{tab:shotzzy_memberships} reports his posterior mean
memberships under the three activity extensions. Profile labels
are specific to each fitted model: P1 in one model does not
necessarily represent the same count pattern as P1 in another. Profile intensities and their interpretations are reported in
Tables~\ref{tab:app_three_state_K7_lambda}
and~\ref{tab:app_three_state_K7_interpretation} for the three-state model,
Tables~\ref{tab:app_shared_gamma_K9_lambda}
and~\ref{tab:app_shared_gamma_K9_interpretation} for the shared Gamma model,
and Tables~\ref{tab:app_reference_gamma_K8_lambda}
and~\ref{tab:app_reference_gamma_K8_interpretation} for the
reference-plus-Gamma model.
The comparisons therefore concern the profiles' characteristics
and changes between settings, rather than matching the profile labels directly.

\begin{table}[H]
\centering
\small
\setlength{\tabcolsep}{3pt}
\begin{tabular}{llrrrrrrrrr}
\hline
Model & Setting
& P1 & P2 & P3 & P4 & P5 & P6 & P7 & P8 & P9\\
\hline
Three-state & Online
& 23.3 & 9.3 & 6.1 & 9.8 & 6.6 & 17.9 & 27.0 & -- & --\\
\(K=7\) & LAN
& 25.9 & 9.8 & 7.1 & 11.7 & 7.7 & 15.8 & 21.9 & -- & --\\[3pt]
Shared Gamma & Online
& 25.3 & 8.4 & 5.0 & 6.3 & 6.8 & 8.4 & 9.9 & 4.7 & 25.2\\
\(K=9\) & LAN
& 27.3 & 9.2 & 4.5 & 7.1 & 8.1 & 7.1 & 8.7 & 6.4 & 21.5\\[3pt]
Reference + Gamma & Online
& 16.5 & 10.7 & 6.4 & 18.4 & 10.5 & 13.1 & 17.9 & 6.6 & --\\
\(K=8\) & LAN
& 18.8 & 11.0 & 7.6 & 15.8 & 13.1 & 9.7 & 17.1 & 6.9 & --\\
\hline
\end{tabular}
\caption{Shotzzy's posterior mean memberships (\%).
Profile labels are model-specific.}
\label{tab:shotzzy_memberships}
\end{table}

Under the three-state model, Shotzzy's largest Online weights
were associated with P7 and P1. P7 was distinguished by strong
planting intensity, whereas P1 had very little planting and
approximately balanced kill and death intensities.
His P7 weight was higher Online than on LAN, at \(27.0\%\)
compared with \(21.9\%\). His weight in P6, which emphasised
Search and Destroy opening engagements, was also slightly
higher Online.\\

Shared Gamma gave a broadly similar combination of a low-planting
profile, P1, and a planting-heavy profile, P9. His P9 weight
was \(25.2\%\) Online and \(21.5\%\) on LAN, while his P1 weight
was slightly higher on LAN.\\

Reference-plus-Gamma distributed his memberships more evenly.
His largest Online weights were in P4, P7, and P1.
These profiles emphasised opening engagements, planting,
and low planting intensity, respectively.
His P4 weight was slightly higher Online, while his P1 weight
was higher on LAN. \\

These estimates suggest differences in how the models describe
Shotzzy's combination of count patterns.

\subsection{Shotzzy's Latent Activity}

Shotzzy's latent activity was examined separately under the three
activity models. Each multiplier describes overall count intensity
relative to that model's fitted memberships and map exposure.

\subsubsection{Three-State Model}

The three-state model with \(K=7\) distinguishes low, reference,
and high activity. Table~\ref{tab:shotzzy_three_state_activity}
reports Shotzzy's posterior state probabilities and mean activity
multipliers for Online and LAN observations. It also reports joint
probabilities comparing his activity across Online and LAN.

\begin{table}[H]
\centering
\small
\setlength{\tabcolsep}{4pt}
\begin{tabular}{llrr}
\hline
Summary & Symbol & Online & LAN\\
\hline
Posterior mean multiplier
& \(\widehat m_i\)
& 1.0004 & 0.9993\\

Mean change relative to one
& \(100(\widehat m_i-1)\)
& \(+0.04\%\) & \(-0.07\%\)\\[3pt]

Low activity
& \(\widehat p_{iL}\)
& 1.32\% & 3.24\%\\

Reference activity
& \(\widehat p_{iR}\)
& \textbf{96.40\%} & \textbf{95.83\%}\\

High activity
& \(\widehat p_{iH}\)
& 2.28\% & 0.93\%\\

Any departure from reference
& \(1-\widehat p_{iR}\)
& 3.60\% & 4.17\%\\
\hline
\multicolumn{4}{l}{\textit{Joint Online-LAN probabilities}}\\[3pt]

Reference in both settings
& \(\Pr(S_{\mathrm{Online}}=1,S_{\mathrm{LAN}}=1)\)
& \multicolumn{2}{r}{92.57\%}\\

Same activity state
& \(\Pr(S_{\mathrm{Online}}=S_{\mathrm{LAN}})\)
& \multicolumn{2}{r}{92.82\%}\\

Higher activity Online
& \(\Pr(S_{\mathrm{Online}}>S_{\mathrm{LAN}})\)
& \multicolumn{2}{r}{5.18\%}\\

Higher activity on LAN
& \(\Pr(S_{\mathrm{LAN}}>S_{\mathrm{Online}})\)
& \multicolumn{2}{r}{2.00\%}\\
\hline
\end{tabular}
\caption{Shotzzy's posterior activity summaries under the
three-state model, \(K=7\). All probabilities are conditional
on \(\mathbf X\) and \(\mathbf e\). Here, \(\widehat p_{iL}\), \(\widehat p_{iR}\), and
\(\widehat p_{iH}\) denote the estimated posterior probabilities
of low, reference, and high activity. The index \(i\) identifies
Shotzzy's observation in the corresponding setting.}
\label{tab:shotzzy_three_state_activity}
\end{table}

Reference activity received most posterior probability in both
settings. The probability of any departure was only \(3.60\%\)
Online and \(4.17\%\) on LAN. His posterior mean multipliers were
also close to one, corresponding to average activity levels
approximately \(0.04\%\) above reference Online and \(0.07\%\)
below reference on LAN.\\

The remaining probability was distributed differently between
settings. Online, high activity was more probable than low activity,
whereas on LAN, low activity was more probable than high activity. However, reference activity remained much more likely in both settings.\\

The joint comparison\footnote{Joint activity probabilities were calculated using matched
MCMC draws. Conditional on the memberships and global parameters
at a given draw, the model treats the two activity states as
independent. Thus, the estimated probability of state \(z\) Online
and state \(z'\) on LAN is
\[
\widehat P_{zz'}
=
\frac{1}{B}\sum_{b=1}^{B}
r_{\mathrm{Online},z}^{(b)}
r_{\mathrm{LAN},z'}^{(b)},
\qquad z,z'\in\{L,R,H\}.
\]
The reported joint summaries are obtained by adding the relevant
state combinations: Reference in both settings as $\widehat P_{RR}$, Same activity state as $\widehat P_{LL}+\widehat P_{RR}+\widehat P_{HH}$, Higher activity Online as $\widehat P_{RL}+\widehat P_{HL}+\widehat P_{HR}$, Higher activity on LAN as $\widehat P_{LR}+\widehat P_{LH}+\widehat P_{RH}$.} reinforces this interpretation. The posterior
probability of reference activity in both settings was \(92.57\%\),
while the probability of the same activity state was
\(92.82\%\).
Higher activity Online received \(5.18\%\) posterior probability,
compared with \(2.00\%\) for higher activity on LAN. Thus, the fitted model indicated that Shotzzy was likely in the same activity state Online and on LAN.\\

Reference activity does not imply identical observed statistics
or memberships across settings. It indicates that the fitted model
generally explained his count levels through exposure and membership,
without requiring an additional low or high activity state.

\subsubsection{Shared Gamma Model}

The shared Gamma model with \(K=9\) allows activity to vary
continuously around one. Table~\ref{tab:shotzzy_shared_gamma_activity} reports his posterior mean
multipliers and probabilities of activity above or below one. For descriptive purposes, multipliers between \(0.95\) and \(1.05\)
are considered close to the baseline. We also examine whether one
setting's multiplier exceeds the other's by more than \(5\%\). 

\begin{table}[H]
\centering
\small
\setlength{\tabcolsep}{4pt}
\begin{tabular}{llrr}
\hline
Summary & Symbol & Online & LAN\\
\hline
Posterior mean multiplier
& \(\widehat m_i\)
& 0.9965 & 0.9870\\

Mean change relative to one
& \(100(\widehat m_i-1)\)
& \(-0.35\%\) & \(-1.30\%\)\\[3pt]

Activity below one
& \(\Pr(V_i<1)\)
& 58.28\% & 73.17\%\\

Activity above one
& \(\Pr(V_i>1)\)
& 41.72\% & 26.83\%\\

Within \(5\%\) of one
& \(\Pr(0.95\leq V_i\leq1.05)\)
& 96.53\% & 95.39\%\\
\hline
\multicolumn{4}{l}{\textit{Joint Online-LAN probabilities}}\\[3pt]

Higher activity Online
& \(\Pr(V_{\mathrm O}>V_{\mathrm L})\)
& \multicolumn{2}{r}{63.69\%}\\

Higher activity on LAN
& \(\Pr(V_{\mathrm L}>V_{\mathrm O})\)
& \multicolumn{2}{r}{36.31\%}\\[3pt]

Multipliers within \(5\%\) of each other
& \(\Pr(1/1.05\leq V_{\mathrm O}/V_{\mathrm L}\leq1.05)\)
& \multicolumn{2}{r}{89.75\%}\\

Online more than \(5\%\) higher
& \(\Pr(V_{\mathrm O}>1.05V_{\mathrm L})\)
& \multicolumn{2}{r}{8.07\%}\\

LAN more than \(5\%\) higher
& \(\Pr(V_{\mathrm L}>1.05V_{\mathrm O})\)
& \multicolumn{2}{r}{2.18\%}\\
\hline
\end{tabular}
\caption{Shotzzy's posterior activity summaries under the shared
Gamma model, \(K=9\). Here, \(\widehat m_i\) estimates
\(E[V_i\mid\mathbf X,\mathbf e]\), while \(V_{\mathrm O}\) and
\(V_{\mathrm L}\) denote Shotzzy's Online and LAN multipliers,
respectively. All probabilities are conditional on
\(\mathbf X\) and \(\mathbf e\). The final three rows divide the possibilities into
multipliers within a factor of \(1.05\), Online more than \(5\%\)
higher, and LAN more than \(5\%\) higher.}
\label{tab:shotzzy_shared_gamma_activity}
\end{table}

The posterior mean multipliers indicated small downward adjustments
relative to the exposure-adjusted means \(\mu_{ij}^{*}\): approximately
\(0.35\%\) Online and \(1.30\%\) on LAN. Activity below one was more
probable on LAN, at \(73.17\%\), than Online, at \(58.28\%\).
Nevertheless, the probability of remaining within \(5\%\) of one
exceeded \(95\%\) in both settings. Thus, the estimated adjustments
were generally small.\\

The probability of higher activity Online\footnote{At each retained MCMC draw \(b\), the conditional
activity distributions are $V_{\mathrm O}\mid\cdots \sim\operatorname{Gamma}
\left(\phi^{(b)}+t_{\mathrm O},
      \phi^{(b)}+b_{\mathrm O}^{(b)}\right)$ and $V_{\mathrm L}\mid\cdots\sim\operatorname{Gamma}
\left(\phi^{(b)}+t_{\mathrm L},
      \phi^{(b)}+b_{\mathrm L}^{(b)}\right)$ where
\(t_s=\sum_jx_{sj}\) and
\(b_s^{(b)}=\sum_j\mu_{sj}^{*(b)}\).
One can independently generate a multiplier from each distribution
within the same draw and estimate $\Pr(V_{\mathrm O}>V_{\mathrm L}\mid\mathbf X,\mathbf e)
\approx
\frac1B\sum_{b=1}^{B}
\mathbf1\{V_{\mathrm O}^{(b)}>V_{\mathrm L}^{(b)}\}$.
The indicator equals one when Online activity exceeds LAN activity.} was \(63.69\%\).
However, the probability that the Online multiplier exceeded the
LAN multiplier by more than \(5\%\) was only \(8.07\%\). The
probability that the multipliers were within \(5\%\) of each other
was \(89.75\%\). These results suggest a modest tendency towards
lower activity on LAN, with most probability assigned to relatively
similar activity levels.\\

Unlike the three-state model, the shared Gamma model gives zero
probability to exactly equal Online and LAN multipliers because
they are continuous. However, the multipliers can still be very
close, indicating little difference in activity between settings. Its contribution here is to describe small continuous
adjustments and their direction, without assigning Shotzzy to a
discrete activity state. 

\subsubsection{Reference-plus-Gamma Model}

The reference-plus-Gamma model with \(K=8\) distinguishes
reference activity, \(W_i=1\), from activity drawn from a
continuous Gamma distribution. Unlike the three-state model,
departures are not restricted to two fixed levels. Unlike
shared Gamma, the model assigns positive probability to
exactly reference activity.\\

Table~\ref{tab:shotzzy_reference_gamma_activity} reports
Shotzzy's posterior activity summaries. The probability of
Gamma-component membership is
\(\Pr(W_i\neq1\mid\mathbf X,\mathbf e)\).
This component permits both lower and higher activity,
so its probability is divided between
\(\Pr(W_i<1\mid\mathbf X,\mathbf e)\) and
\(\Pr(W_i>1\mid\mathbf X,\mathbf e)\).

\begin{table}[H]
\centering
\small
\setlength{\tabcolsep}{4pt}
\begin{tabular}{llrr}
\hline
Summary & Symbol & Online & LAN\\
\hline
Posterior mean
& \(E[W_i\mid\mathbf X,\mathbf e]\)
& \(1.00007\) & \(0.99991\)\\[3pt]

Reference activity
& \(\Pr(W_i=1\mid\mathbf X,\mathbf e)\)
& \(99.39\%\) & \(99.44\%\)\\[3pt]

Gamma component
& \(\Pr(W_i\neq1\mid\mathbf X,\mathbf e)\)
& \(0.61\%\) & \(0.56\%\)\\[3pt]

Below reference
& \(\Pr(W_i<1\mid\mathbf X,\mathbf e)\)
& \(0.24\%\) & \(0.41\%\)\\[3pt]

Above reference
& \(\Pr(W_i>1\mid\mathbf X,\mathbf e)\)
& \(0.37\%\) & \(0.15\%\)\\
\hline
\end{tabular}
\caption{Shotzzy's posterior activity summaries under the
reference-plus-Gamma model, \(K=8\). Probabilities below,
at, and above one sum to \(100\%\).}
\label{tab:shotzzy_reference_gamma_activity}
\end{table}

The fitted model assigned approximately \(99.4\%\) posterior
probability to reference activity in each setting. The posterior mean
multipliers were also extremely close to one, indicating
negligible average adjustments relative to the
exposure-adjusted means \(\mu_{ij}^{*}\).
The small remaining probability favoured higher activity
Online and lower activity on LAN, although neither setting
showed strong evidence of departure from reference activity.\\

This model therefore gives a different description from
shared Gamma. Shared Gamma represents Shotzzy's activity
through a continuous multiplier, whereas reference-plus-Gamma
indicates that a separate activity adjustment was probably
unnecessary for either observation. His counts were largely
explained by his estimated memberships and mode-specific
map exposure.

\section{Discussion and Future Developments}
This paper extends the Poisson partial membership model by
distinguishing variation in overall activity from variation in
profile membership. The proposed extensions allow observations
to exhibit unusually high or low counts across several features
without necessarily requiring a change in their estimated
memberships. The three specifications provide complementary
descriptions of activity, allowing its direction, magnitude,
and prevalence to be investigated.\\

The simulation results demonstrate the benefits of this
distinction. Across all ten scenarios involving distinct profiles
and additional count variation, each activity extension achieved
lower overall membership error than the ordinary Poisson model.
The extensions also reduced false mixed-membership classifications
and improved prediction in several settings, while maintaining
similar membership accuracy in the absence of additional activity
variation.\\

The reference-plus-Gamma model performed particularly well when
activity variation was concentrated in a subset of observations.
When \(\epsilon=0.2\) in the first experiment, it reduced mean
absolute membership error by approximately \(39.5\%\) and the
false mixed-membership rate from \(24.27\%\) to \(2.95\%\)
relative to Poisson. When activity variation was widespread,
the two Gamma extensions performed similarly. Improvements in
membership accuracy also persisted under sparse counts,
alternative activity distributions, and omitted feature-specific
variation. The results further identified circumstances requiring
care, particularly when profiles were nearly proportional or
when recognising genuinely mixed observations was of primary
interest.\\

The Call of Duty application illustrates the additional
interpretation provided by the proposed extensions. Although
the three-state model achieved the highest cross-validation
score, predictive differences between the leading models were
small. Nevertheless, all three extensions provided a consistent
interpretation of Shotzzy's activity. His estimated combination
of profiles differed somewhat between Online and LAN matches,
while his overall activity remained close to its expected level
in both settings. The proposed framework therefore allows
differences in a player's playing style and overall activity
to be examined separately. A more comprehensive analysis of
all 48 professional players is presented in Appendices~\ref{app:three_state}-\ref{app:reference_gamma},
including detailed profile interpretations and visual comparisons
of individual memberships and latent activity across Online
and LAN settings under each of the three extensions.\\

A natural extension is to model shared and feature-specific
variation together:
\[
X_{ij}\mid\boldsymbol{\tau}_i,C_i,U_{ij},e_i,
\boldsymbol{\lambda}
\sim
\operatorname{Poisson}\!\left(\mu_{ij}^{*}C_iU_{ij}\right),
\]
where \(C_i\) is shared across features and the \(U_{ij}\)'s
are independent feature-specific multipliers. Independent
mean-one multipliers would preserve the exposure-adjusted
expected counts. The final simulation experiment demonstrated
that feature-specific variation can be attributed to shared
activity when the former is omitted. Estimating both sources
of variation would provide a more flexible framework for
distinguishing differences in profile membership, overall
activity, and variation confined to individual features.

\appendix
\section{Three-State Activity Model}
\label{app:three_state}

Full-data summaries use all 96 Online and LAN observations from the 48 retained players, combining 1,800 draws from three chains. Models use their selected numbers of $K$ profiles. Profile numbers are specific to each model and are not matched across models.\\

\subsection{Profile Intensities and Interpretations}
Under this model, $\lambda_{kj}$ is the feature intensity per map for full membership in profile $k$ at $S_i=1$. Tables~\ref{tab:app_three_state_K7_lambda} and~\ref{tab:app_three_state_K7_interpretation} give posterior means and descriptive interpretations. 

\begin{table}[H]
\centering
\small
\setlength{\tabcolsep}{4pt}
\begin{tabular}{lrrrrrrr}
\toprule
Feature & P1 & P2 & P3 & P4 & P5 & P6 & P7 \\
\midrule
\multicolumn{8}{l}{\textit{Hardpoint}}\\
Kills & 30.81 & 26.05 & 14.79 & 24.53 & 35.38 & 27.04 & 30.57 \\
Deaths & 28.96 & 24.37 & 30.20 & 20.15 & 17.32 & 31.14 & 28.62 \\
Assists & 12.79 & 14.41 & 13.34 & 10.30 & 12.28 & 6.27 & 9.11 \\
\addlinespace[3pt]
\multicolumn{8}{l}{\textit{Search and Destroy}}\\
Kills & 7.77 & 5.37 & 3.80 & 8.43 & 7.77 & 10.48 & 7.66 \\
Deaths & 6.92 & 6.07 & 6.79 & 5.18 & 4.52 & 6.95 & 7.36 \\
Assists & 2.55 & 2.31 & 2.07 & 2.48 & 2.65 & 1.30 & 1.96 \\
Opening kills & 3.32 & 0.73 & 0.55 & 1.76 & 0.50 & 6.68 & 1.88 \\
Opening deaths & 2.68 & 0.88 & 1.22 & 0.91 & 0.22 & 6.17 & 3.06 \\
Plants & 0.02 & 0.63 & 1.41 & 0.24 & 6.39 & 4.27 & 56.51 \\
Defuses & 0.38 & 0.63 & 0.14 & 1.12 & 2.26 & 0.39 & 0.30 \\
Clutch wins & 0.22 & 0.16 & 0.31 & 0.83 & 1.33 & 0.24 & 0.10 \\
\addlinespace[3pt]
\multicolumn{8}{l}{\textit{Control}}\\
Kills & 22.66 & 24.38 & 15.31 & 30.58 & 23.45 & 26.66 & 27.56 \\
Deaths & 21.68 & 22.52 & 24.00 & 20.37 & 16.34 & 23.45 & 27.37 \\
Assists & 7.98 & 13.03 & 11.76 & 13.72 & 10.80 & 5.12 & 7.42 \\
Capture ticks & 3.16 & 9.40 & 15.71 & 47.85 & 19.21 & 12.57 & 7.86 \\
\bottomrule
\end{tabular}
\caption{Posterior mean profile intensities for the three-state model, $K=7$. Each entry is a count per map of the corresponding game mode for full membership in profile $k$ at $S_i=1$.}
\label{tab:app_three_state_K7_lambda}
\end{table}

\begin{table}[H]
\centering
\footnotesize
\begin{tabular}{@{}lp{0.23\textwidth}p{0.64\textwidth}@{}}
\toprule
Profile & Description & Interpretation \\
\midrule
P1 & Low planting & Very low planting intensity, relatively frequent opening engagements, and similar kill and death intensities in respawn modes. \\[2pt]
P2 & Respawn assists & Relatively high assist intensities in Hardpoint and Control, with lower Search and Destroy kill intensity. \\[2pt]
P3 & Low slaying & Low kill intensities in Hardpoint and Search and Destroy, with higher deaths and Control capture ticks. \\[2pt]
P4 & Control objectives & High Control kill and capture-tick intensities, with fewer deaths and relatively high defusing. \\[2pt]
P5 & Efficient slaying & High Hardpoint kill intensity relative to deaths, alongside relatively high defusing and clutch wins. \\[2pt]
P6 & Opening engagements & High Search and Destroy kill and opening-engagement intensities, with comparatively few assists. \\[2pt]
P7 & Planting emphasis & Very high planting intensity, with lower defusing and clutch-win intensities. \\[2pt]
\bottomrule
\end{tabular}
\caption{Descriptive interpretations of the three-state profiles. Labels describe fitted count patterns rather than fixed player roles.}
\label{tab:app_three_state_K7_interpretation}
\end{table}

\clearpage

\subsection{Player Memberships}

\begin{figure}[!htbp]
\centering
\includegraphics[width=\textwidth,height=.74\textheight,keepaspectratio]{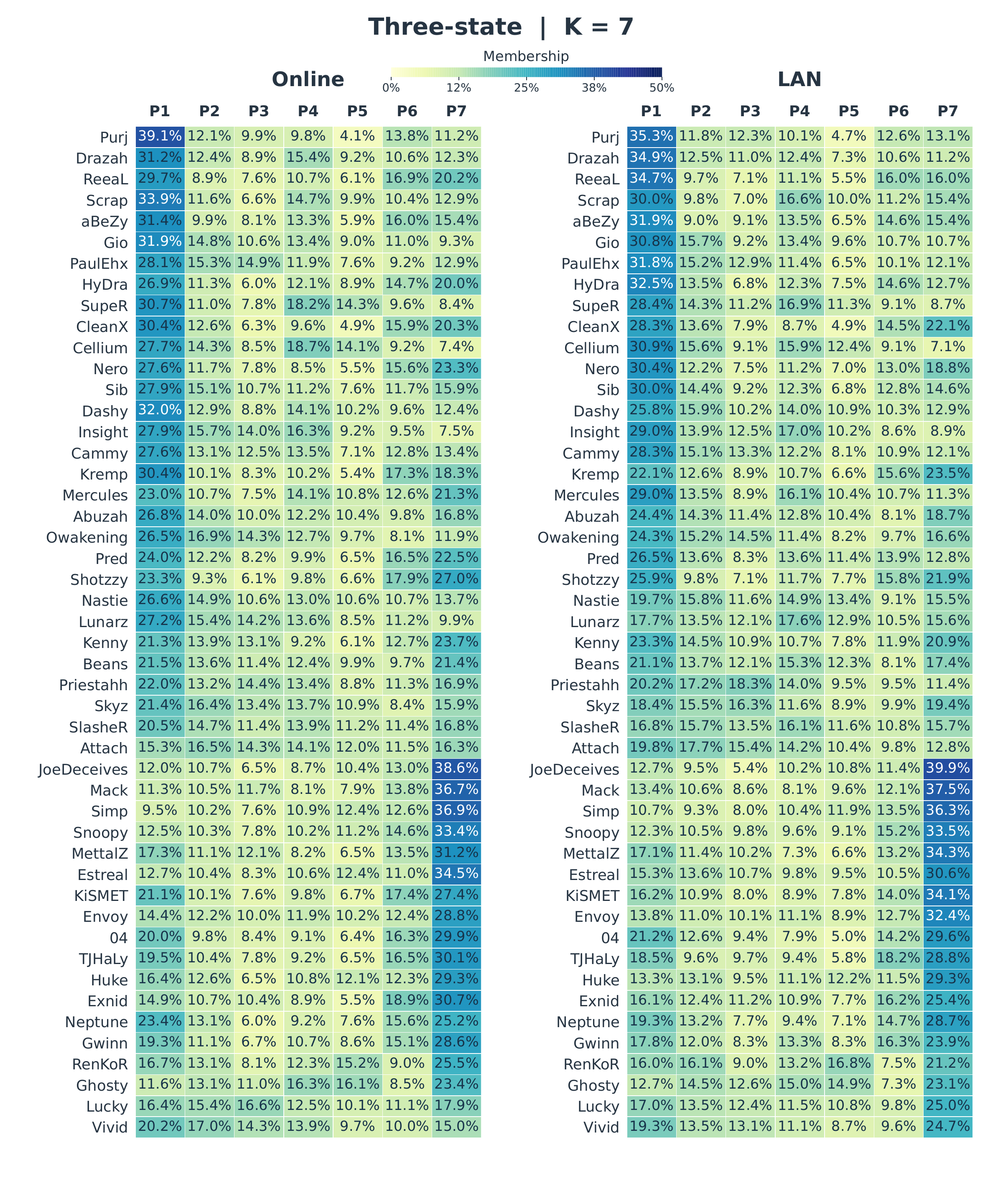}
\caption{Posterior mean player memberships under the three-state model, $K=7$. Darker cells indicate larger memberships; all 48 players are shown in both settings.}
\label{fig:app_three_state_K7_memberships}
\end{figure}

Figure~\ref{fig:app_three_state_K7_memberships} shows posterior mean memberships for every retained player, separately for Online and LAN. Players are ordered by their largest membership averaged across settings; this order is also used in the activity figures. These means do not assign players to a single profile.

\clearpage

\subsection{Latent Activity}

Table~\ref{tab:app_three_state_K7_activity_parameters} gives the global low and high multipliers, the probability $\epsilon$ of a non-reference state, and the low-state share $q$. These are shared model parameters, rather than separate parameters for each player.

\begin{table}[H]
\centering
\small
\begin{tabular}{lrrr}
\toprule
Parameter & Posterior mean & Posterior median & 95\% credible interval \\
\midrule
$s_L$ & 0.778 & 0.900 & $(0.170,\,0.997)$ \\
$s_H$ & 1.436 & 1.062 & $(1.006,\,3.785)$ \\
$\epsilon$ & 0.075 & 0.056 & $(0.004,\,0.231)$ \\
$q$ & 0.418 & 0.356 & $(0.008,\,0.984)$ \\
\bottomrule
\end{tabular}
\caption{Posterior summaries of the global activity parameters.}
\label{tab:app_three_state_K7_activity_parameters}
\end{table}

The reference state had the largest posterior probability for all 96 observations. The highest high-state probability was 33.9\% for Nero Online, followed by 25.5\% for RenKoR LAN. Cellium LAN had the highest low-state probability, 14.6\%. These probabilities describe uncertainty about an activity state; they are not percentage changes in counts.

\begin{figure}[!htbp]
\centering
\includegraphics[width=\textwidth,height=.74\textheight,keepaspectratio]{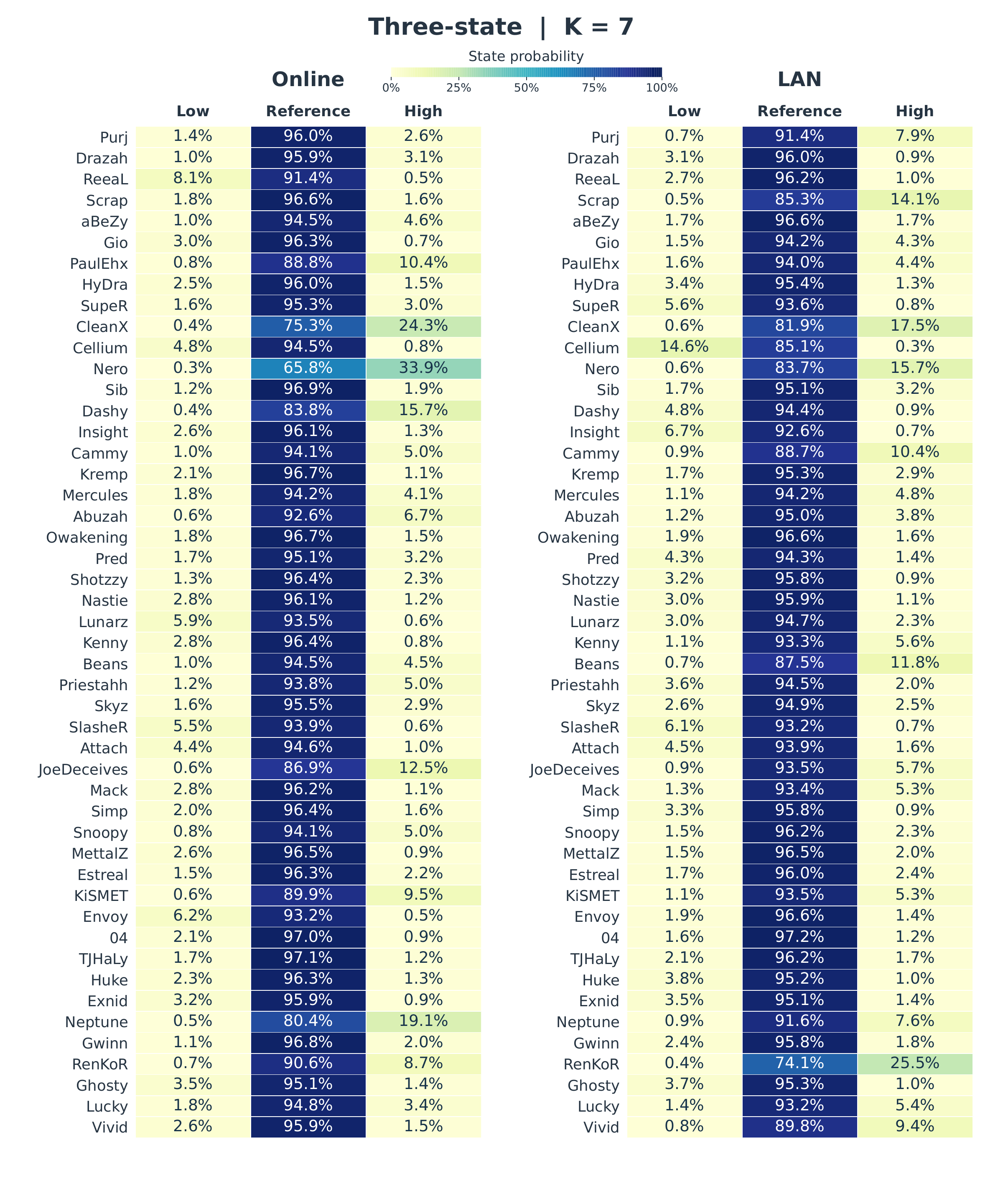}
\caption{Posterior probabilities of the low ($S_i=s_L$), reference ($S_i=1$), and high ($S_i=s_H$) activity states. The three probabilities sum to 100\% for each player--setting observation.}
\label{fig:app_three_state_K7_activity}
\end{figure}

\clearpage

\clearpage
\section{Shared Gamma Activity Model}
\label{app:shared_gamma}
\subsection{Profile Intensities and Interpretations}
The shared Gamma model assigns one multiplier $V_i\sim\operatorname{Gamma}(\phi,\phi)$ to each player--setting observation. Since $E[V_i]=1$, $\lambda_{kj}$ gives the profile intensity per map averaged over activity. Tables~\ref{tab:app_shared_gamma_K9_lambda} and~\ref{tab:app_shared_gamma_K9_interpretation} summarise the nine profiles. 

\begin{table}[H]
\centering
\small
\setlength{\tabcolsep}{4pt}
\begin{tabular}{lrrrrrrrrr}
\toprule
Feature & P1 & P2 & P3 & P4 & P5 & P6 & P7 & P8 & P9 \\
\midrule
\multicolumn{10}{l}{\textit{Hardpoint}}\\
Kills & 26.97 & 25.22 & 22.58 & 23.71 & 24.98 & 46.27 & 33.46 & 26.19 & 28.04 \\
Deaths & 27.58 & 29.05 & 36.22 & 25.48 & 21.72 & 27.50 & 36.45 & 20.59 & 27.31 \\
Assists & 11.42 & 14.92 & 12.57 & 12.04 & 10.09 & 5.41 & 7.79 & 12.78 & 8.69 \\
\addlinespace[3pt]
\multicolumn{10}{l}{\textit{Search and Destroy}}\\
Kills & 6.65 & 5.61 & 4.26 & 6.32 & 12.54 & 9.59 & 6.35 & 9.55 & 7.73 \\
Deaths & 7.15 & 7.43 & 8.21 & 5.28 & 6.08 & 7.02 & 7.82 & 4.95 & 6.97 \\
Assists & 2.23 & 2.62 & 2.01 & 2.12 & 2.96 & 1.76 & 1.34 & 3.80 & 1.99 \\
Opening kills & 2.83 & 1.90 & 1.03 & 0.32 & 3.37 & 5.28 & 1.99 & 1.02 & 1.90 \\
Opening deaths & 2.08 & 2.06 & 1.01 & 0.15 & 1.49 & 2.71 & 2.69 & 0.42 & 3.13 \\
Plants & 0.02 & 0.32 & 0.68 & 1.64 & 0.16 & 1.36 & 8.67 & 1.82 & 197.00 \\
Defuses & 0.22 & 0.41 & 0.12 & 1.23 & 1.48 & 0.89 & 0.25 & 2.17 & 0.37 \\
Clutch wins & 0.13 & 0.10 & 0.33 & 0.50 & 1.30 & 0.15 & 0.30 & 1.85 & 0.08 \\
\addlinespace[3pt]
\multicolumn{10}{l}{\textit{Control}}\\
Kills & 21.67 & 28.95 & 29.70 & 24.26 & 31.98 & 78.27 & 33.76 & 27.17 & 28.46 \\
Deaths & 21.72 & 25.82 & 27.64 & 19.09 & 20.69 & 48.08 & 25.87 & 18.70 & 27.34 \\
Assists & 9.19 & 17.81 & 13.93 & 11.09 & 13.29 & 10.80 & 8.17 & 15.35 & 8.58 \\
Capture ticks & 20.45 & 10.90 & 31.41 & 11.95 & 43.43 & 2.29 & 5.64 & 24.05 & 8.69 \\
\bottomrule
\end{tabular}
\caption{Posterior mean profile intensities for the shared Gamma model, $K=9$. Each entry is a count per map of the corresponding game mode, averaged over activity.}
\label{tab:app_shared_gamma_K9_lambda}
\end{table}

\begin{table}[H]
\centering
\footnotesize
\begin{tabular}{@{}lp{0.23\textwidth}p{0.64\textwidth}@{}}
\toprule
Profile & Description & Interpretation \\
\midrule
P1 & Low planting & Very low planting intensity, broadly balanced kills and deaths, and relatively high Control capture ticks. \\[2pt]
P2 & Respawn assists & High Hardpoint and Control assist intensities, with lower Search and Destroy kills than deaths. \\[2pt]
P3 & Respawn deaths & High Hardpoint death intensity, lower Search and Destroy kill intensity, and high Control capture ticks. \\[2pt]
P4 & SnD support & Few opening engagements, relatively high planting and defusing, and fewer deaths in Search and Destroy. \\[2pt]
P5 & SnD slaying & High Search and Destroy kill intensity, defusing and clutch wins, alongside high Control capture ticks. \\[2pt]
P6 & High respawn counts & Very high Hardpoint and Control kill intensities, with relatively few assists and Control capture ticks. \\[2pt]
P7 & Planting and deaths & Relatively high planting and opening-death intensities, with lower assists and Control capture ticks. \\[2pt]
P8 & Efficient SnD & More Search and Destroy kills than deaths, with high defusing and clutch-win intensities. \\[2pt]
P9 & Planting emphasis & Extremely high planting intensity, with low clutch-win intensity and roughly balanced respawn kills and deaths. \\[2pt]
\bottomrule
\end{tabular}
\caption{Descriptive interpretations of the shared Gamma profiles. Labels describe fitted count patterns rather than fixed player roles.}
\label{tab:app_shared_gamma_K9_interpretation}
\end{table}

\clearpage

\subsection{Player Memberships}

\begin{figure}[!htbp]
\centering
\includegraphics[width=\textwidth,height=.74\textheight,keepaspectratio]{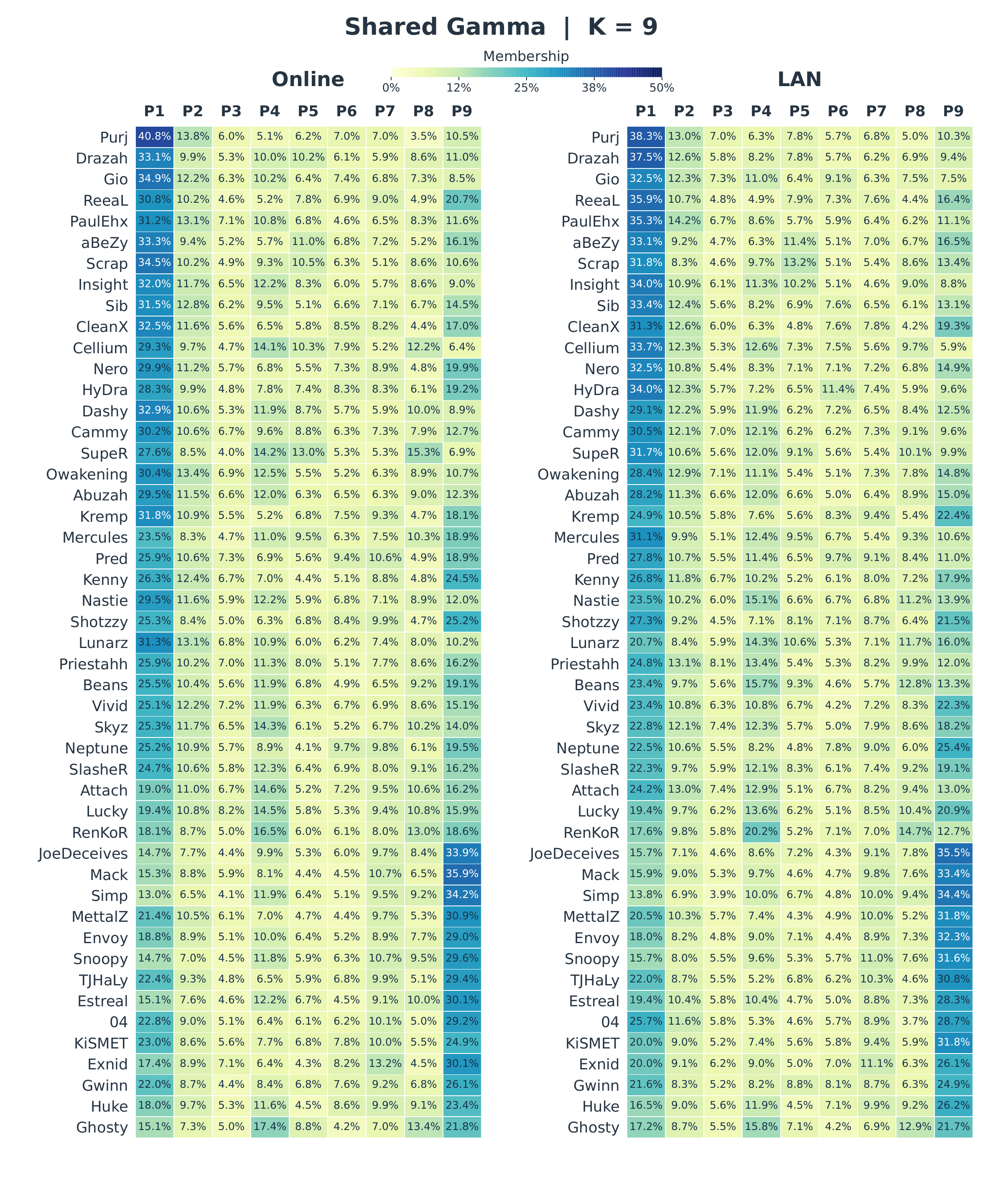}
\caption{Posterior mean player memberships under the shared gamma model, $K=9$. Darker cells indicate larger memberships; all 48 players are shown in both settings.}
\label{fig:app_shared_gamma_K9_memberships}
\end{figure}

Figure~\ref{fig:app_shared_gamma_K9_memberships} shows posterior mean memberships for every retained player, separately for Online and LAN. Players are ordered by their largest membership averaged across settings; this order is also used in the activity figures. These means do not assign players to a single profile.

\clearpage

\subsection{Latent Activity}

\begin{figure}[!htbp]
\centering
\includegraphics[width=\textwidth,height=.74\textheight,keepaspectratio]{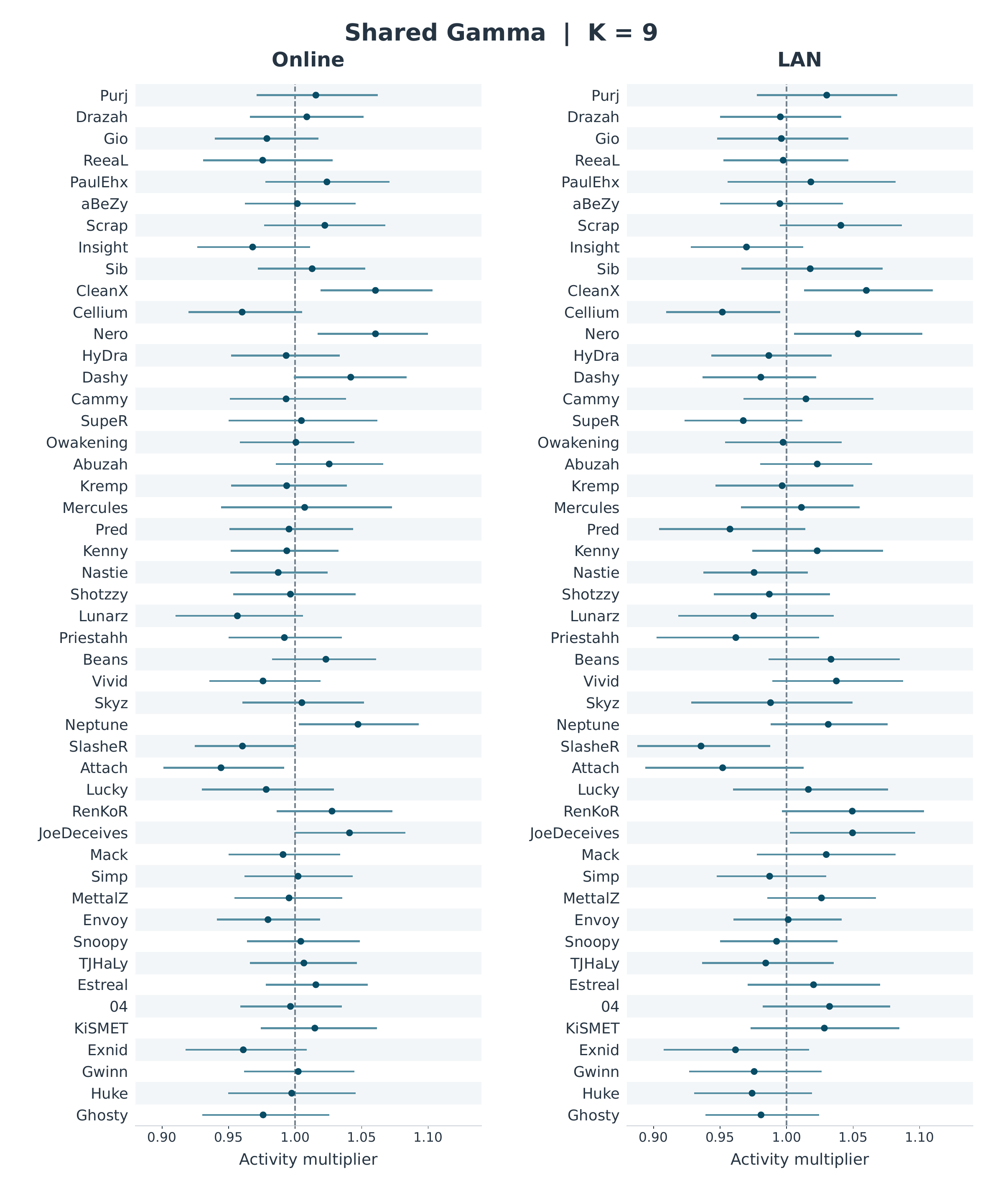}
\caption{Posterior mean shared Gamma activity multipliers (points) and 95\% credible intervals (lines). The dashed line marks $V_i=1$.}
\label{fig:app_shared_gamma_K9_activity}
\end{figure}

The shared Gamma multiplier is continuous and does not assign players to three activity states. Figure~\ref{fig:app_shared_gamma_K9_activity} shows posterior mean multipliers with 95\% credible intervals. Table~\ref{tab:app_shared_gamma_K9_activity_parameters} summarises $\phi$; larger values imply less population activity variation.

\begin{table}[H]
\centering
\small
\begin{tabular}{lrrr}
\toprule
Parameter & Posterior mean & Posterior median & 95\% credible interval \\
\midrule
$\phi$ & 439.711 & 432.460 & $(313.346,\,587.311)$ \\
\bottomrule
\end{tabular}
\caption{Posterior summaries of the global activity parameters.}
\label{tab:app_shared_gamma_K9_activity_parameters}
\end{table}

Posterior mean multipliers were generally close to one. Nero Online had a mean of 1.060, while SlasheR LAN had a mean of 0.936. A multiplier above one indicates higher counts than expected after
accounting for the player's memberships and the number of maps
played in each mode.

\clearpage

\clearpage
\section{Reference-Plus-Gamma Activity Model}
\label{app:reference_gamma}
\subsection{Profile Intensities and Interpretations}
The reference-plus-Gamma model assigns $W_i=1$ with probability $1-\epsilon$ and a mean-one Gamma multiplier with probability $\epsilon$. Therefore, $\lambda_{kj}$ gives the profile intensity per map averaged over activity. Tables~\ref{tab:app_reference_gamma_K8_lambda} and~\ref{tab:app_reference_gamma_K8_interpretation} summarise the eight fitted profiles.

\begin{table}[H]
\centering
\small
\setlength{\tabcolsep}{4pt}
\begin{tabular}{lrrrrrrrr}
\toprule
Feature & P1 & P2 & P3 & P4 & P5 & P6 & P7 & P8 \\
\midrule
\multicolumn{9}{l}{\textit{Hardpoint}}\\
Kills & 28.72 & 18.48 & 35.47 & 35.20 & 28.93 & 25.53 & 29.84 & 26.86 \\
Deaths & 29.79 & 26.21 & 20.56 & 28.75 & 22.31 & 29.43 & 27.51 & 17.69 \\
Assists & 14.28 & 10.29 & 13.66 & 7.54 & 10.09 & 3.36 & 11.23 & 9.77 \\
\addlinespace[3pt]
\multicolumn{9}{l}{\textit{Search and Destroy}}\\
Kills & 6.90 & 6.62 & 4.61 & 9.11 & 10.05 & 9.00 & 7.42 & 7.96 \\
Deaths & 6.88 & 6.46 & 5.41 & 7.57 & 5.32 & 8.22 & 6.89 & 4.70 \\
Assists & 2.59 & 1.93 & 1.86 & 1.88 & 2.67 & 2.42 & 2.46 & 2.15 \\
Opening kills & 2.56 & 1.34 & 0.33 & 5.11 & 4.57 & 6.09 & 1.23 & 1.18 \\
Opening deaths & 2.50 & 1.72 & 0.16 & 5.37 & 2.50 & 8.19 & 2.05 & 0.67 \\
Plants & 0.02 & 0.72 & 2.58 & 1.15 & 0.11 & 15.27 & 142.80 & 2.42 \\
Defuses & 0.39 & 0.22 & 0.95 & 0.29 & 1.17 & 0.30 & 0.38 & 1.65 \\
Clutch wins & 0.17 & 0.32 & 0.47 & 0.08 & 0.82 & 0.15 & 0.10 & 1.75 \\
\addlinespace[3pt]
\multicolumn{9}{l}{\textit{Control}}\\
Kills & 20.80 & 21.36 & 23.10 & 31.84 & 24.94 & 27.32 & 26.64 & 30.59 \\
Deaths & 22.31 & 22.57 & 19.60 & 26.71 & 17.72 & 25.90 & 26.97 & 20.41 \\
Assists & 9.73 & 10.80 & 10.19 & 5.61 & 9.19 & 2.94 & 9.51 & 14.41 \\
Capture ticks & 5.70 & 10.55 & 7.58 & 2.11 & 21.02 & 2.25 & 10.88 & 41.41 \\
\bottomrule
\end{tabular}
\caption{Posterior mean profile intensities for the reference-plus-Gamma model, $K=8$. Each entry is a count per map of the corresponding game mode averaged over activity.}
\label{tab:app_reference_gamma_K8_lambda}
\end{table}

\begin{table}[H]
\centering
\footnotesize
\begin{tabular}{@{}lp{0.23\textwidth}p{0.64\textwidth}@{}}
\toprule
Profile & Description & Interpretation \\
\midrule
P1 & Low planting & Very low planting intensity, high Hardpoint assists, and broadly similar kill and death intensities. \\[2pt]
P2 & Low HP slaying & Lower Hardpoint kills than deaths, with more balanced Search and Destroy and Control intensities. \\[2pt]
P3 & Hardpoint slaying & High Hardpoint kill intensity relative to deaths, with fewer Search and Destroy kills and opening engagements. \\[2pt]
P4 & Opening engagements & High opening-kill and opening-death intensities, strong respawn kill intensities, and relatively few assists. \\[2pt]
P5 & SnD slaying & High Search and Destroy kill intensity relative to deaths, with low planting and relatively high defusing. \\[2pt]
P6 & Few assists & Very low assist intensities, high opening-death intensity, and high planting intensity. \\[2pt]
P7 & Planting emphasis & Extremely high planting intensity, with low clutch-win intensity and broadly balanced respawn kills and deaths. \\[2pt]
P8 & Control objectives & High Control kill and capture-tick intensities, alongside high Search and Destroy defusing and clutch wins. \\[2pt]
\bottomrule
\end{tabular}
\caption{Descriptive interpretations of the reference-plus-Gamma profiles. Labels describe fitted count patterns rather than fixed player roles.}
\label{tab:app_reference_gamma_K8_interpretation}
\end{table}

\clearpage

\subsection{Player Memberships}

\begin{figure}[H]
\centering
\includegraphics[width=\textwidth,height=.74\textheight,keepaspectratio]{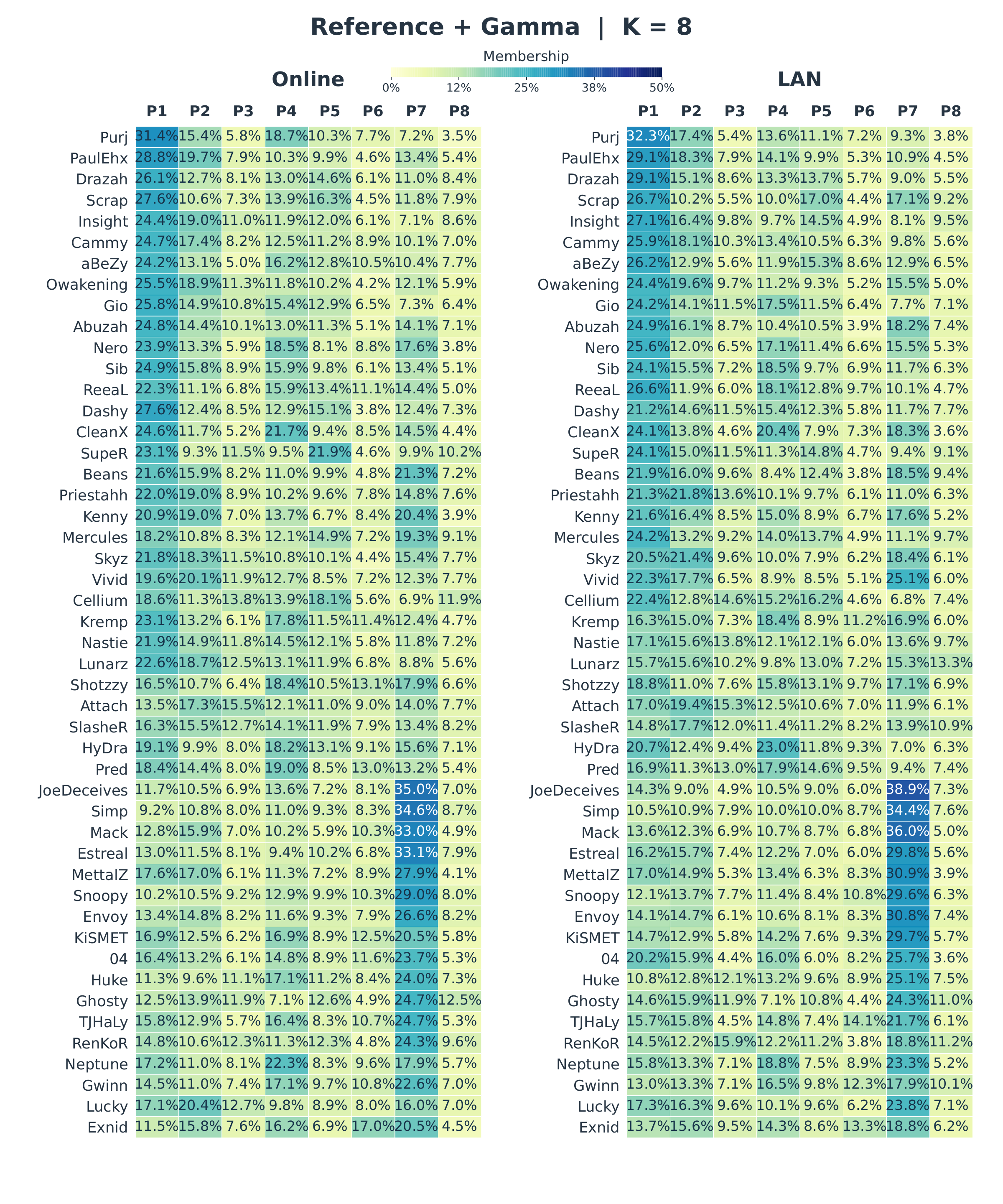}
\caption{Posterior mean player memberships under the reference + gamma model, $K=8$. Darker cells indicate larger memberships; all 48 players are shown in both settings.}
\label{fig:app_reference_gamma_K8_memberships}
\end{figure}

Figure~\ref{fig:app_reference_gamma_K8_memberships} shows posterior mean memberships for every retained player, separately for Online and LAN. Players are ordered by their largest membership averaged across settings; this order is also used in the activity figures. These means do not assign players to a single profile.

\clearpage

\subsection{Latent Activity}

\begin{figure}[H]
\centering
\includegraphics[width=\textwidth,height=.74\textheight,keepaspectratio]{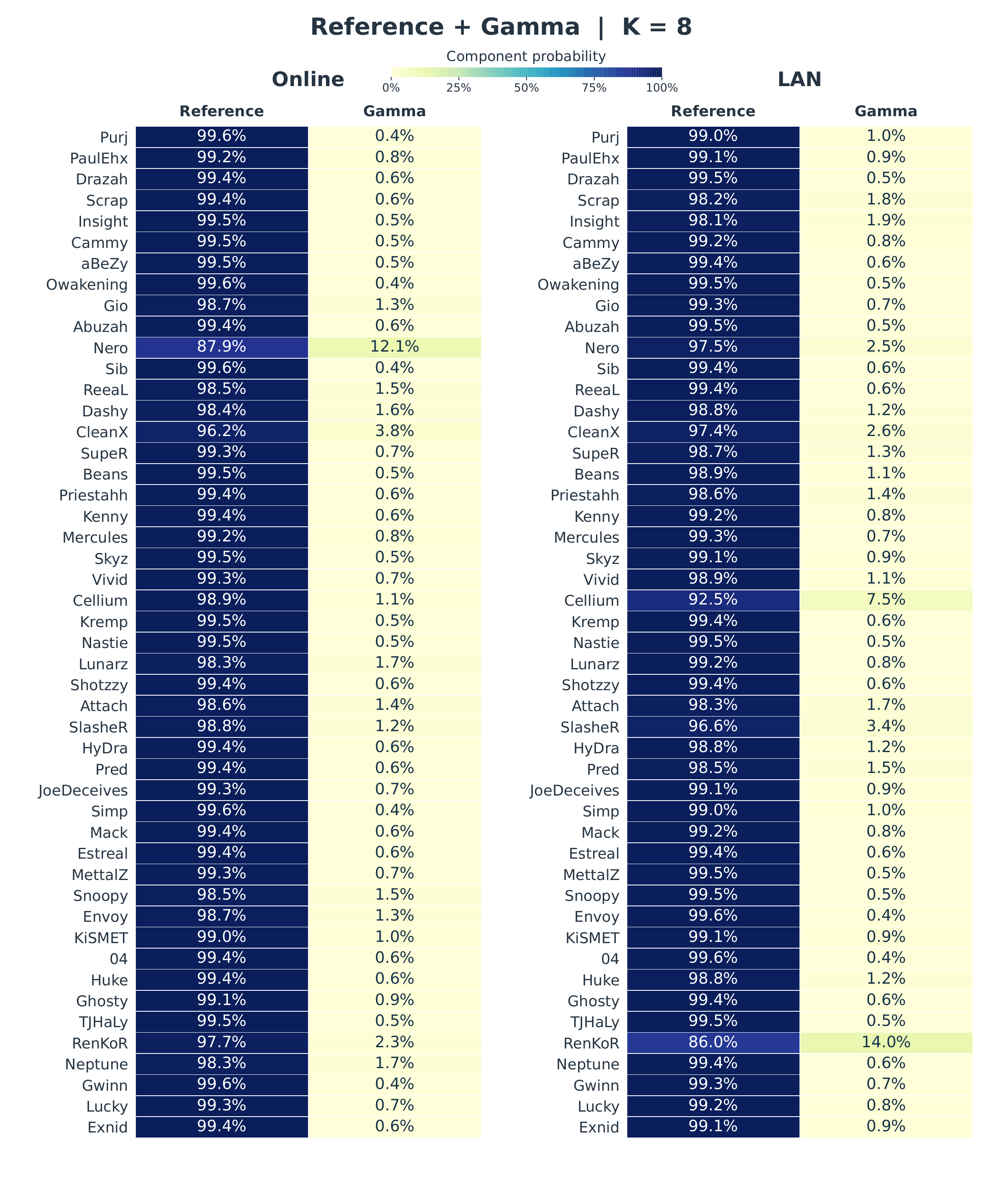}
\caption{Posterior probabilities of reference-component membership ($W_i=1$) and Gamma-component membership. The two probabilities sum to 100\% for each player-setting observation.}
\label{fig:app_reference_gamma_K8_activity}
\end{figure}

Table~\ref{tab:app_reference_gamma_K8_activity_parameters} summarises the global Gamma shape-rate parameter $\phi$ and the probability $\epsilon$ of belonging to the Gamma component. Figure~\ref{fig:app_reference_gamma_K8_activity} shows each player's
posterior probabilities of reference and Gamma-component membership,
calculated as described in the posterior activity section.
The Gamma component allows activity below or above one, so its
probability indicates a departure from the reference component
rather than specifically higher activity.

\begin{table}[H]
\centering
\small
\begin{tabular}{lrrr}
\toprule
Parameter & Posterior mean & Posterior median & 95\% credible interval \\
\midrule
$\epsilon$ & 0.022 & 0.014 & $(0.001,\,0.088)$ \\
$\phi$ & 49.369 & 42.145 & $(6.102,\,129.929)$ \\
\bottomrule
\end{tabular}
\caption{Posterior summaries of the global activity parameters.}
\label{tab:app_reference_gamma_K8_activity_parameters}
\end{table}

\begin{figure}[H]
\centering
\includegraphics[width=\textwidth,height=.74\textheight,keepaspectratio]{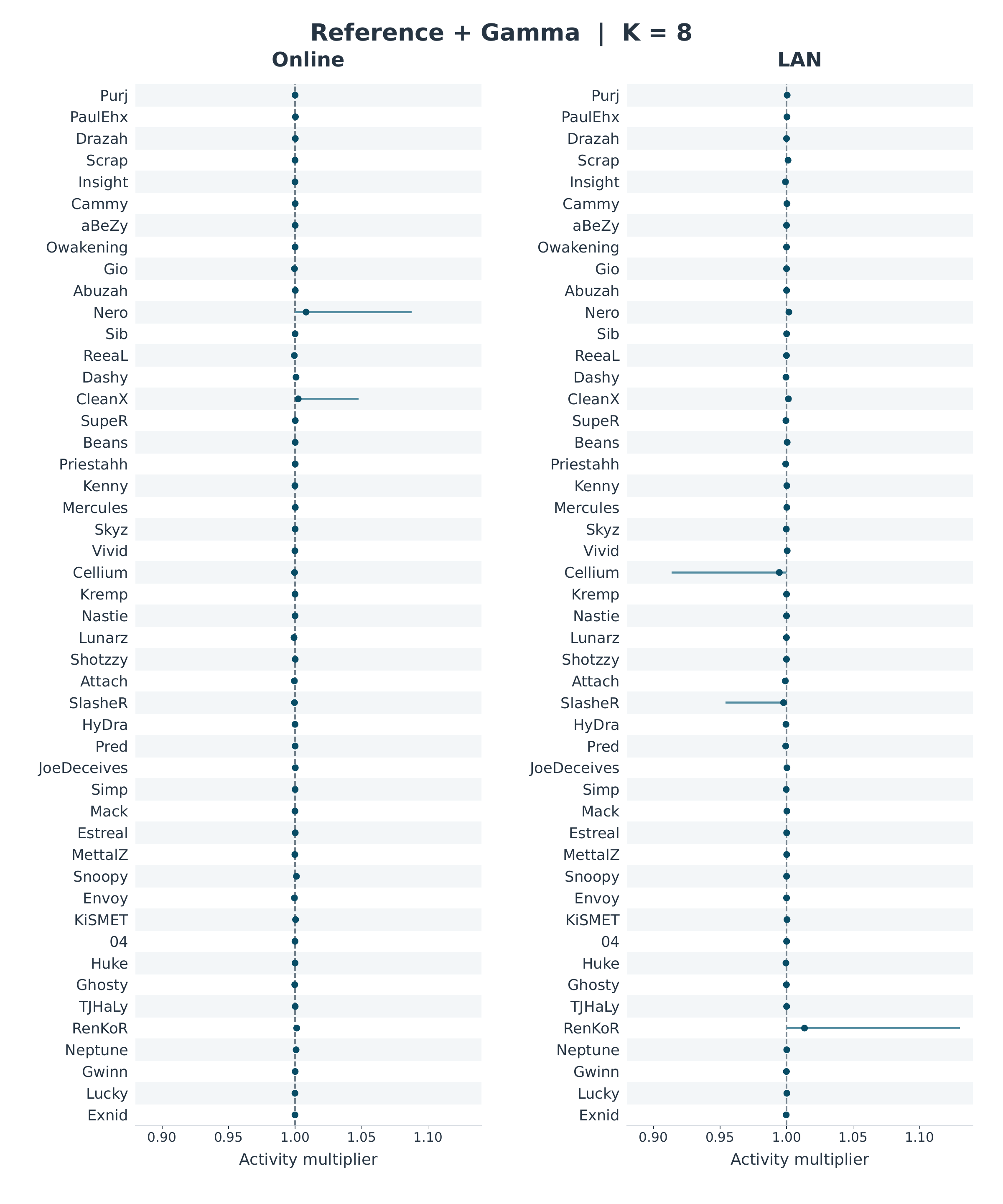}
\caption{Posterior mean reference-plus-Gamma activity multipliers (points) and 95\% credible intervals (lines), including uncertainty about component membership. The dashed line marks $W_i=1$; collapsed intervals reflect posterior mass at the reference value.}
\label{fig:app_reference_gamma_K8_multipliers}
\end{figure}

The reference component had the largest posterior probability for every observation. The highest Gamma-component probabilities were 14.0\% for RenKoR LAN and 12.1\% for Nero Online. Figure~\ref{fig:app_reference_gamma_K8_multipliers} also shows posterior mean multipliers and 95\% credible intervals. These summaries include the reference point mass at one, so an interval can collapse to $[1,1]$ while a small posterior probability of Gamma-component membership remains.

\clearpage

\bibliographystyle{unsrtnat}

\bibliography{main}

\end{document}